\documentclass[11pt,letterpaper]{article}
\usepackage[T1]{fontenc}
\usepackage{lmodern,microtype}
\usepackage[hmargin=1.12in,vmargin=1in]{geometry}
\usepackage{amsmath,amssymb,amsthm}
\usepackage{enumitem,tikz}
\usetikzlibrary{arrows.meta,decorations.pathreplacing,calc,positioning,fit,backgrounds,shapes.geometric}
\usepackage{todonotes}
\usepackage[font=small,labelfont=bf,labelsep=period,skip=9pt]{caption}
\newif\ifcolorfigures
\colorfigurestrue
\ifcolorfigures
  \colorlet{ink}{black}
  \definecolor{sea}{RGB}{24,78,165}
  \definecolor{warm}{RGB}{180,42,36}
  \colorlet{stone}{black!60}
  \colorlet{ice}{black!7}
  \colorlet{mist}{black!4}
\else
  \colorlet{ink}{black}
  \colorlet{sea}{black!86}
  \colorlet{warm}{black}
  \colorlet{stone}{black!74}
  \colorlet{ice}{black!10}
  \colorlet{mist}{black!4}
\fi
\colorlet{thin}{stone!38}
\tikzset{
  every picture/.style={line cap=round,line join=round,>=Latex,
                         text=ink,font=\small},
  term/.style={circle,draw=ink,fill=white,line width=.76pt,
     minimum size=18.6pt,inner sep=0pt,outer sep=.4pt,font=\small},
  picked/.style={term,draw=ink,fill=white,double,double distance=1.3pt,
     line width=.65pt,text=ink},
  pale/.style={term,fill=mist,draw=thin,text=stone},
  point/.style={circle,fill=ink,inner sep=2.05pt,outer sep=.3pt},
  arc/.style={-{Latex[length=5.2pt,width=4.0pt]},
              draw=ink,line width=.83pt},
  flow/.style={arc,draw=sea,line width=1.15pt},
  gone/.style={arc,draw=warm,dash pattern=on 3.15pt off 2.05pt,line width=1.02pt},
  region/.style={fill=ice,draw=none},
  tag/.style={font=\small,text=stone,inner sep=1pt},
  panel/.style={font=\small\bfseries,text=ink,inner sep=0pt},
  guide/.style={draw=stone!53,line width=.5pt},
  note/.style={font=\footnotesize,text=stone,inner sep=1pt},
  edge label/.style={inner sep=1.2pt,font=\small},
}

\usepackage[hyperfootnotes=false,colorlinks=true,linkcolor=blue!55!black,
  citecolor=green!40!black,urlcolor=blue!55!black]{hyperref}
\newtheorem{theorem}{Theorem}
\newtheorem{lemma}{Lemma}[section]

\newtheorem{corollary}[theorem]{Corollary}
\theoremstyle{definition}
\newtheorem{definition}[theorem]{Definition}
\theoremstyle{remark}
\newtheorem{remark}[lemma]{Remark}
\theoremstyle{plain}
\newtheorem*{mainagain}{Theorem~\ref{thm:main}}
\newtheorem*{compressionagain}{Theorem~\ref{thm:compression}}
\newcommand{\dfvs}{\textnormal{\textsc{Directed Feedback Vertex Set}}}
\newcommand{\dfas}{\textnormal{\textsc{Directed Feedback Arc Set}}}
\newcommand{\ls}{\log^{*}}
\newcommand{\Reach}{\operatorname{Reach}}
\newcommand{\tail}{\operatorname{tail}}
\newcommand{\Proc}{\textnormal{\textsc{Process}}}
\newcommand{\CutOff}{\textnormal{\textsc{CutOff}}}
\newcommand{\FindSep}{\textnormal{\textsc{FindSeparator}}}
\newcommand{\opt}{\tau}
\newcommand{\Group}{\textnormal{\textsc{FindGroup}}}
\newcommand{\dout}{\delta^+}

\newcommand{\sref}[1]{Section~\ref{#1}}
\newcommand{\fig}[1]{Figure~\ref{#1}}
\newcommand{\arxiv}[1]{\href{https://arxiv.org/abs/#1}{arXiv\kern.08em:#1}}

\title{\huge When Recursion is Better than Permutation\\[.45em]
\LARGE Breaking the Factorial Barrier for\\
\LARGE Directed Feedback Vertex Set}
\author{Daniel Lokshtanov\thanks{Department of Computer Science, University of California Santa Barbara, USA.
    \href{mailto:daniello@ucsb.edu}{\texttt{daniello@ucsb.edu}}}
  \and M. S. Ramanujan\thanks{Department of Computer Science, University of Warwick, UK.
    \href{mailto:r.maadapuzhi-sridharan@warwick.ac.uk}
         {\texttt{r.maadapuzhi-sridharan@warwick.ac.uk}}}
  \and Saket Saurabh\thanks{The Institute of Mathematical Sciences, HBNI, Chennai, India, and
    Institute for Informatics, University of Bergen, Norway.
    \href{mailto:saket@imsc.res.in}{\texttt{saket@imsc.res.in}}}}
\hypersetup{pdfauthor={Daniel Lokshtanov, M. S. Ramanujan, Saket Saurabh}}
\date{}
\hypersetup{pdftitle={When Recursion is Better than Permutation: Breaking the Factorial Barrier for Directed Feedback Vertex Set}}
\begin{document}
\pagenumbering{gobble}
\maketitle
\vspace*{.55cm}
\begin{abstract}
\normalsize
We break the factorial barrier for \dfvs{}, resolving the
$o(k\log k)$-exponent question that has stood since the problem was
proved fixed-parameter tractable in 2008. On an $n$-vertex, $m$-arc
digraph and an integer $k\ge 1$, our algorithm finds a
minimum feedback vertex set of size at most $k$, or reports that none
exists, in $2^{O(k(1+\ls k))}(n+m)$ time and polynomial space, where
$\ls$ is the iterated logarithm.

In 2008, Chen, Liu, Lu, O'Sullivan, and Razgon settled the
fixed-parameter tractability of \dfvs{} with a $4^k k!\,n^{O(1)}$-time
algorithm, where the factorial arises from guessing how at most $k+1$
distinguished vertices, called terminals, appear in a topological order
after the deletions. For nearly two decades, this $k!$ factor survived
every improvement on general digraphs, from the first linear-time
algorithm of Lokshtanov, Ramanujan, and Saurabh to the
$k!\,2^{o(k)}(n+m)$ bound of Xiong and Xiao. Our algorithm achieves
nearly single-exponential running time on arbitrary digraphs using only
elementary separator techniques, leaving only the iterated-logarithm
factor $\ls k$ in the exponent.
%
\end{abstract}
\clearpage
\pagenumbering{arabic}

\section{Introduction}\label{sec:intro}

A \emph{directed feedback vertex set} of a digraph $G$ is a vertex
subset $X\subseteq V(G)$ such that $G-X$ is acyclic. In \dfvs{} (DFVS),
we are given an $n$-vertex, $m$-arc digraph $G$ and an integer $k\ge 0$,
and we ask whether $G$ admits a directed feedback vertex set of size at
most $k$.

In 2008, Chen, Liu, Lu, O'Sullivan, and Razgon~\cite{CLLOR} resolved one
of the most famous open problems in parameterized complexity at the time
by proving that DFVS is fixed-parameter tractable in
$4^k k!\,n^{O(1)}$ time. Already in their original paper, they asked
whether DFVS admits a single-exponential parameterized algorithm, and in
their influential work on slightly superexponential parameterized
problems, Lokshtanov, Marx, and Saurabh~\cite{LMS} explicitly asked
whether the $2^{O(k\log k)}$ dependence on the solution size is optimal.

Over the following two decades, the surrounding landscape has changed
dramatically. Every other aspect of the running time was tightened, with
Lokshtanov, Ramanujan, and Saurabh~\cite{LRS} eliminating the $n$
successive compression steps to obtain a linear-time
$O(4^k k!\,k^5(n+m))$ bound and Xiong and Xiao~\cite{XX} interleaving
terminal selection with cut selection to reach $k!\,2^{o(k)}(n+m)$ time.
Kim, Kratsch, Pilipczuk, and Wahlstr\"om~\cite{KKPW} even proved the
weighted variant to be fixed-parameter tractable by introducing the
powerful directed flow-augmentation technique. Yet the factorial barrier
itself has persisted. Even eliminating the entire $2^{o(k)}$ factor
in~\cite{XX} would leave the leading term $k\log k$ in the exponent
untouched, and single-exponential exact algorithms were not known even on
planar digraphs until the very recent result of Lokshtanov, Saurabh, and
Xue~\cite{LSX}.

The difficulty of making progress on this question is perhaps best
illustrated by the open problems presented by
Saurabh~\cite[Slide~19]{Saurabh17} at the 2017 School on Recent Advances
in Parameterized Complexity in Tel Aviv. In addition to asking whether a
$2^{o(k\log k)}n^{O(1)}$-time algorithm exists, Saurabh proposed the
considerably more modest goal of obtaining an $O^*((k/100)^k)$-time
algorithm or, more ambitiously, an $O^*((k/\log k)^k)$-time algorithm
(where $O^*$ suppresses polynomial factors in the input size). Bonamy,
Kowalik, Nederlof, Pilipczuk, Soca{\l}a, and Wrochna~\cite{BKNPSW}
explicitly identified the existence of a $2^{o(k\log k)}n^{O(1)}$-time
algorithm as a challenging open problem, and as recently as 2025, Dirks,
Gerhard, Grobler, Mouawad, and Siebertz~\cite{DGGMS} described it as a
major open problem.

We break the factorial barrier on arbitrary digraphs, resolving this
$o(k\log k)$-exponent question in the affirmative and bringing the
running time within an iterated-logarithm factor of single-exponential.
Notably, our algorithm is completely elementary,
relying only on standard directed important-separator branching and
basic graph-theoretic arguments.


\newcommand{\mainTheorem}{%
Given an $n$-vertex, $m$-arc digraph and an integer $k\ge 1$, we can
find a minimum feedback vertex set if one of size at most $k$ exists,
and correctly report failure otherwise, in $2^{O(k(1+\ls k))}(n+m)$
time and polynomial space.}
\begin{theorem}\label{thm:main}
\mainTheorem
\end{theorem}

Here $\ls k$ denotes the iterated logarithm, so the exponent is not only
$o(k\log k)$ but even $o(k\log\log k)$, though whether the $\ls k$
factor can be eliminated to achieve $2^{O(k)}n^{O(1)}$ time remains
open. (For $k=0$, a linear-time acyclicity test suffices.) As we show in
Corollary~\ref{cor:dfas}, the same time and space bounds extend to
\dfas{}, even when only a specified subset of the arcs may be deleted.

To see why the $k!$ factor persisted for so long, consider the
\emph{compression} version of DFVS, where we are given a feedback vertex
set of size $k+1$ (whose members we call \emph{terminals}) and wish to
find one of size at most $k$. The classical algorithm guesses which
terminals survive and their topological order in the resulting directed
acyclic graph (DAG). After deleting the non-surviving terminals, it
suffices to destroy all return paths to surviving terminals and all
paths from a surviving terminal to an earlier one, because every
directed cycle meets a terminal. The resulting Skew-Multicut instance can
be solved in $2^{O(k)}n^{O(1)}$ time. While there are only $2^{k+1}$
choices for the surviving subset, there can be as many as $(k+1)!$ ways
to order it, and each call to compression in~\cite{LRS} faces this exact
ordering bottleneck. The reason this bottleneck proved so hard to bypass
is that the topological order is hidden behind the unknown deletions.
Trying to build the order one terminal at a time~\cite{XX} still
branches on up to $k$ candidate sinks at each step, whereas planning
several steps ahead breaks down under standard cut-pushing arguments
because pushing a cut for one terminal can alter what other terminals
reach.

An indication that this bottleneck might be avoidable on general
digraphs could be inferred from the work of Lokshtanov, Misra, Ramanujan,
Saurabh, and Zehavi~\cite{LMRSZ}, who gave a single-exponential-time
factor-2 approximation. Their algorithm avoids guessing a permutation by
recursively guessing which terminals appear in the first and second
halves of a topological order. Turning that approach into an exact
algorithm stalls on the cost of separating the two halves, where a
greedy choice can lose a factor of 2 in the worst case. Pursuing a
tighter approximation recently led us to a better-than-2 approximation
in $2^{O(k)}n^{O(1)}$ time, and pushing that line of thought further
yielded the present exact algorithm at the cost of only an
iterated-logarithm factor in the exponent.

Our core technical contribution is an algorithm for the arc-deletion
version of compression, where every arc of the input digraph is
designated as either \emph{permitted} (meaning it may be deleted) or
\emph{permanent}.

\newcommand{\compressionTheorem}{%
Let $G$ be a digraph of size $N=|V(G)|+|E(G)|$ with a specified set of
permitted arcs, and let $W$ be a set of $h\ge 1$ vertices meeting every
directed cycle of $G$. Given $G$, $W$ and an integer $k\ge 0$, we can
find a set of at most $k$ permitted arcs whose deletion makes $G$
acyclic, or correctly conclude that no such set exists, in
$2^{O((h+k)(1+\ls h))}N$ time and polynomial space.}
\begin{theorem}\label{thm:compression}
\compressionTheorem
\end{theorem}

Reducing vertex-deletion compression to arc deletion keeps $h\le k+1$,
and combining Theorem~\ref{thm:compression} with the recursive
compression framework of~\cite{LRS} yields Theorem~\ref{thm:main}.



\paragraph{Organization.}
\sref{sec:model} introduces the arc-deletion compression formulation,
the vertex-to-arc reduction, and our notation for directed important
separators. \sref{sec:overview} gives a self-contained technical
overview explaining how our algorithm builds on ideas
from~\cite{LRS,LMRSZ} while avoiding their obstacles. Finally,
\sref{sec:alg} presents the algorithm and its analysis.


\section{Preliminaries}\label{sec:model}

In the arc-deletion compression problem of Theorem~\ref{thm:compression},
we are given a digraph $G$ whose arcs are partitioned into permitted and
permanent arcs, an integer budget $k\ge 0$, and a set $W$ of $h\ge 1$
\emph{terminals} meeting every directed cycle of $G$. We allow loops
and distinguish parallel arcs. All logarithms are to base two, and for a
positive integer $D$ we write $\ls D$ for the number of applications of
the map $D\mapsto\lceil\log D\rceil$ needed to reach $1$.

To reduce vertex deletion to this compression problem, suppose $W_0$ is
a known feedback vertex set of a digraph $J$. We construct $G$ by
replacing each vertex $v$ with a permitted arc $v^-v^+$ and each arc
$uv$ with a permanent arc $u^+v^-$, setting $W=\{v^-:v\in W_0\}$. Every
cycle in $J$ expands to a cycle in $G$, and conversely every cycle in
$G$ alternates between the two kinds of arcs and therefore projects to a
cycle in $J$. This yields both the terminal condition and a
cost-preserving correspondence between solutions. Because the arc
$v^-v^+$ is permitted even when $v^-\in W$, deleting a member of $W_0$
requires no separate guess.

In the standard iterative compression framework~\cite{RSV,CLLOR}, we
start from the empty graph and insert the vertices of the input one by
one. At each insertion, the previous solution together with the newly
added vertex forms a feedback vertex set of size at most $k+1$, and if
compression fails then the current induced subgraph already requires
more than $k$ deletions. Thus the case $h\le k+1$ captures the
parameter dependence of our main result, and we obtain linear
dependence on the graph size in \sref{sec:linear}.

\subsection{Notation and important separators}\label{sec:cuts}

For a digraph $J$ and a vertex subset $X\subseteq V(J)$, we write
$\dout_J(X)$ for the set of arcs leaving $X$ and $\Reach_J(X)$ for the
set of vertices reachable from $X$ in $J$, including $X$ itself. We
abbreviate $\Reach_J(\{x\})$ to $\Reach_J(x)$ and omit the graph
subscript when it is clear from context. A return path from $x$ to
itself must use at least one arc. We write $J-X$ for deleting a vertex
set $X$ and $J-F$ for deleting an arc set $F$.

For a source $s$ and a target set $T$ with $s\notin T$, a
\emph{separator} is a set $F$ of permitted arcs whose deletion destroys
all paths from $s$ to $T$. We write $R(F)$ for the set of vertices
reachable from $s$ after deleting $F$, and we say that a separator $K$
\emph{dominates} $F$ if $|K|\le |F|$ and $R(K)\supseteq R(F)$. A
separator is \emph{important} if it is inclusion-minimal and no
dominating separator has a strictly larger reachable set. For each arc
of a minimal separator $F$, some source--target path meets $F$ in just
that arc, so $F=\dout(R(F))$. Moreover, every separator admits an
important dominator, obtained by first maximizing the reachable set
under inclusion among its dominators and then removing any redundant
arcs.

We use important separators in the sense of Marx~\cite{Marx}, in the
directed arc formulation of~\cite[Proposition~8.35 and
Theorem~8.36]{CFK} and~\cite[Proposition~4 and Theorem~5]{XX}. There
are at most $4^k$ important separators of size at most $k$. Branching
independently on separators of size up to $k$ across $k$ steps would
give a naive bound of $4^{k^2}$, whereas if the separator sizes
$a_1,\ldots,a_r$ along a branch sum to at most $k$, the product of the
bounds is only $\prod_i 4^{a_i}\le 4^k$. Throughout the analysis, we
count the binary choices needed to specify both these sizes and the
corresponding separators.

\section{Technical overview}\label{sec:overview}
We give a high-level overview motivating the key ingredients of our
algorithm, explaining the relation to prior work and the obstacles one
must address. We begin by setting out three guiding ideas against the
backdrop of~\cite{LRS,LMRSZ}, and we then develop the mechanisms that
realize them in the three subsections below.

\paragraph{Idea 1. Recursion inside compression.}
Our starting point is the linear-time algorithm of Lokshtanov,
Ramanujan, and Saurabh~\cite{LRS}, which uses recursion to replace the
iterative loop of iterative compression. The single-exponential
factor-2 approximation of Lokshtanov, Misra, Ramanujan, Saurabh, and
Zehavi~\cite{LMRSZ} uses recursion a second time, \emph{inside}
compression, by halving the number of terminals in each recursive
instance. We also recurse inside compression to decide which terminals
to process together, but instead of halving the terminal count, we
bound how many terminals any single terminal can reach in the unknown
DAG. Each recursive round reduces this reachability bound from some $D>1$
to $\lceil\log D\rceil$ in every child call.

%
%

\begin{figure}[htbp]
\centering
\begin{tikzpicture}[
  inner vertex/.style={circle,fill=ink,inner sep=2.1pt,outer sep=.3pt},
  cut vertex/.style={circle,draw=warm,line width=.95pt,minimum size=13pt,
    inner sep=0pt,outer sep=.42pt,fill=white,
    path picture={\fill[warm] (path picture bounding box.center) circle (2.0pt);}}]
  \foreach \i/\offset in {1/0,2/7.65}{
    \begin{scope}[xshift=\offset cm]
    \ifnum\i=1
      \node[panel] at (3,2.02) {(a)\quad Separate $a$ from $b$};
      \node[term,minimum size=22pt] (a) at (0,0) {$a$};
      \node[cut vertex] (p) at (1.50,0) {};
      \node[inner vertex] (v) at (3,0) {};
      \node[cut vertex] (q) at (4.50,0) {};
    \else
      \node[panel] at (3,2.02) {(b)\quad Also cut returns to $a$};
      \node[picked,minimum size=22pt] (a) at (0,0) {$a^+$};
      \node[inner vertex] (p) at (1.50,0) {};
      \node[cut vertex] (v) at (3,0) {};
      \node[inner vertex] (q) at (4.50,0) {};
      \node[term,minimum size=22pt] (ar) at (6,1.18) {$a^-$};
    \fi
    \node[term,minimum size=22pt] (b) at (6,0) {$b$};
    \draw[flow] (a)--(p);
    \draw[flow] (p)--(v);
    \draw[arc] (v)--(q);
    \draw[arc] (q)--(b);
    \draw[arc] (b) to[out=245,in=295,looseness=1.15] (v);
    \ifnum\i=1
      \draw[arc] (v) to[out=115,in=65,looseness=1.15] (a);
    \else
      \draw[flow] (v) to[out=58,in=180] (ar);
    \fi
    \node[edge label] at (1.50,-.43) {$p$};
    \node[edge label] at (3,.44) {$v$};
    \node[edge label] at (4.50,.43) {$q$};
    \end{scope}
  }
  \draw[guide] (6.825,-1.14)--(6.825,2.20);
\end{tikzpicture}
\caption{\textbf{Two deletions or one.}
The terminals $a,b$ are undeletable. The rings mark the vertices
chosen by the cuts. In (a), the two extremal $a$--$b$ separators are
$\{p\}$ and $\{q\}$. Deleting $p$ alone leaves the cycle through $b$,
and deleting $q$ alone leaves the cycle through $a$. In (b), the path
$a^+pva^-$ rules out $\{q\}$. Now $\{v\}$ is an important separator
of $a^+$ from $\{a^-,b\}$ and hits both cycles of the original graph.}
\label{fig:two-extremes}
\end{figure}
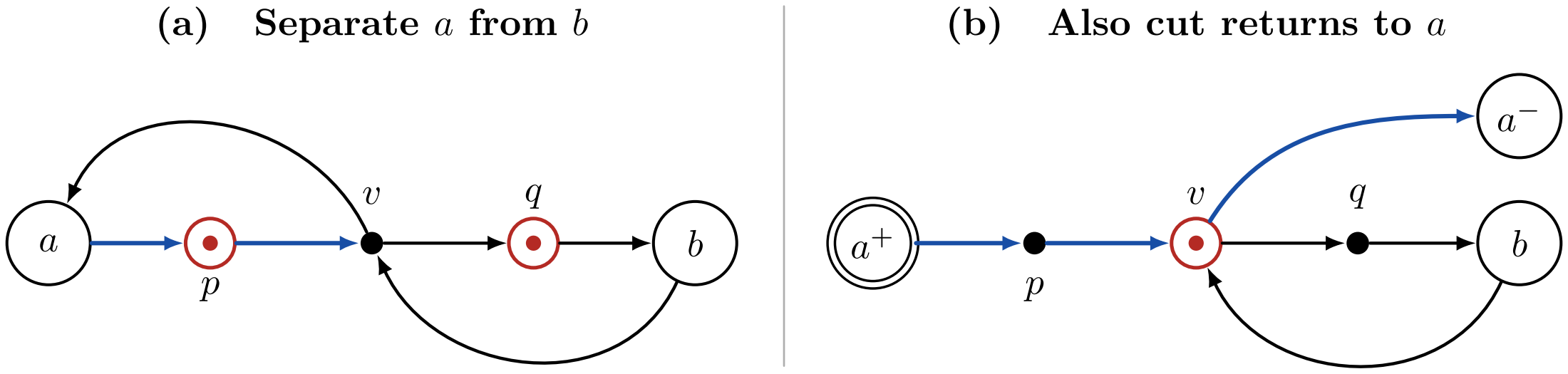

\paragraph{Idea 2. Splitting with separators while staying exact.}
To see where~\cite{LMRSZ} loses a factor of 2, let us recall its
vertex-deletion recursion~\cite[Section~1.2.1]{LMRSZ}. After guessing
and deleting the intersection of the known and unknown solutions, we
hold a set $W$ of undeletable terminals meeting every cycle and an
unknown solution $S$ disjoint from $W$. Guessing the earlier half $B$
and later half $A$ of the terminals in a topological order of the DAG
left by $S$ guarantees that $S$ contains a minimal $A$--$B$ separator
$K$. Let $L_B$ be an important $A$--$B$ vertex separator dominating
$K$, and define $L_A$ symmetrically in the reverse graph. Because
pushing $K$ toward $B$ keeps every vertex of $K\setminus L_B$ unable
to reach $B$, while pushing toward $A$ keeps every vertex of
$K\setminus L_A$ unreachable from $A$, replacing $S$ by
$(S\setminus K)\cup L_A\cup L_B$ preserves feasibility. As
\fig{fig:two-extremes}(a) illustrates, deleting only one of the two
extremal separators can leave a directed cycle intact.

Spending up to $2|K|$ deletions in place of $|K|$ buys the algorithm of~\cite{LMRSZ} a
useful ``decoupling'' property. After deleting $L_A\cup L_B$, no strongly
connected component intersects both $A$ and $B$, so the algorithm can solve
the two halves \emph{independently} after guessing how to split the
remaining budget, losing at most a factor of 2 overall. In our exact
algorithm, we still split the graph along a reachable side rather than
guessing a full permutation, but we avoid taking two separators and
doubling the budget. Instead, we process one closed side first using a
single-sided cut that also destroys return paths (as in
\fig{fig:two-extremes}(b)), discard that acyclic side, and then solve
the remaining graph with the leftover exact budget.

\paragraph{Idea 3. Paying for dependent recursive calls.}
Processing one side before the other introduces a new obstacle. If we
simply guess a bipartition of the $h=|W|$ terminals into two halves
and let the deletions made on the first half determine the instance
seen by the second, then trying every order of the first half and, for
each one, every order of the second gives
             $\binom{h}{h/2}\bigl((h/2)!\bigr)^2=h!$,
which is the same as enumerating all permutations in a different order. In the
approximation algorithm~\cite{LMRSZ}, independence made the running
times of the two halves \emph{add} rather than multiply, so geometric
halving summed to $O(h)$ bits along each root-to-leaf path. Because
our recursive calls depend on one another, we must count the binary
choices made by \emph{all} calls at a given recursion depth together.
This forces us to design both an exact single-sided decomposition and
a much steeper reduction per depth than halving, dropping from $D$ to
$\lceil\log D\rceil$ so that only $\ls h$ depths are needed.

In the rest of this section, we explain how our algorithm achieves
these goals in three steps. First, \sref{sec:ideas} shows how an
optimum decomposes cleanly along the set of vertices reachable from a
chosen terminal in the unknown DAG without spending extra budget. Next,
\sref{sec:two-uses} shows how fixing a single canonical optimum lets us
use important separators twice, once to cut off a sink terminal and
once to identify all terminals reachable from a chosen terminal before
committing any deletions. Finally, \sref{sec:light-idea} shows how
recursive pivoting reduces the maximum number of terminals reachable
from any single terminal from $D$ to $\lceil\log D\rceil$ at a total
cost of $O(h+k)$ binary choices per recursion depth.

\subsection{Decomposing an optimum along a reachable set}\label{sec:ideas}

Returning to the arc-deletion formulation of \sref{sec:model}, fix a
minimum permitted feedback arc set $Q$ of size at most $k$ and write
$H=G-Q$. Temporarily imagine that $H$ is visible, choose a terminal
$x$, and let $R=\Reach_H(x)$. Since every arc leaving $R$ in $G$
belongs to $Q$ and deleting these exits makes cycles inside $R$
disjoint from cycles outside $R$, writing $\opt$ for the minimum permitted
feedback arc set size yields the exact cost decomposition
\begin{equation}\label{eq:overview-split}
 \opt(G)=\opt(G[R])+|\dout_G(R)|+\opt(G-R),
\end{equation}
proved formally in \sref{sec:sides}. The first two terms give the
exact cost of making $R$ acyclic and cutting all of its exits, while
the third is the remaining budget required after discarding $R$.

\begin{figure}[htbp]
\centering
\begin{tikzpicture}[scale=0.75, transform shape]
 \path[region] (7.58,1.36)
   .. controls (7.58,2.53) and (5.90,3.67) .. (3.24,3.67)
   .. controls (1.10,3.67) and (.06,2.93) .. (.06,1.30)
   .. controls (.06,.17) and (2.79,.04) .. (4.66,.04)
   .. controls (6.68,.04) and (7.58,.17) .. cycle;
 \node[tag,text=sea] at (3.99,1.70) {$R$};
 \node[picked] (x) at (.84,1.39) {$x$};
 \node[picked] (a) at (4.12,2.64) {$a$};
 \node[picked] (b) at (5.41,1.09) {$b$};
 \node[term] (y) at (9.62,1.09) {$y$};
 \node[term] (z) at (12.03,2.64) {$z$};
 \node[term] (c) at (14.56,1.09) {$c$};
 \draw[flow] (x) to[bend right=11] (a);
 \draw[gone] (a) to[bend right=22] (x);
 \draw[flow] (x) to[bend right=15] (b);
 \draw[arc] (y) to[bend right=11] (a);
 \draw[arc] (y)--(b);
 \draw[gone] (b) to[bend right=21] (y);
 \draw[arc] (z)--(y);
 \draw[arc] (y)--(c);
 \node[tag] at (13.25,2.10) {$G-R$};
 \node[edge label,text=warm] at (2.37,3.02) {internal};
 \node[edge label,text=warm] at (8.37,.28) {exit};
 \node at (2.51,-.51) {$\opt(G[R])=1$};
 \node at (7.56,-.51) {$|\dout_G(R)|=1$};
 \node at (12.61,-.51) {$\opt(G-R)=0$};
\end{tikzpicture}
\caption{\textbf{The two costs of discarding a side.}
All six vertices are terminals. The two digons force the only
permitted deletions (dashed). Deleting $b\to y$ cuts the only exit
of $R=\Reach_H(x)$, while deleting $a\to x$ breaks the cycle inside $R$.
Both arcs entering $R$ can stay. The costs in~\eqref{eq:overview-split}
sum to $1+1+0=2$.}\label{fig:side}
\end{figure}
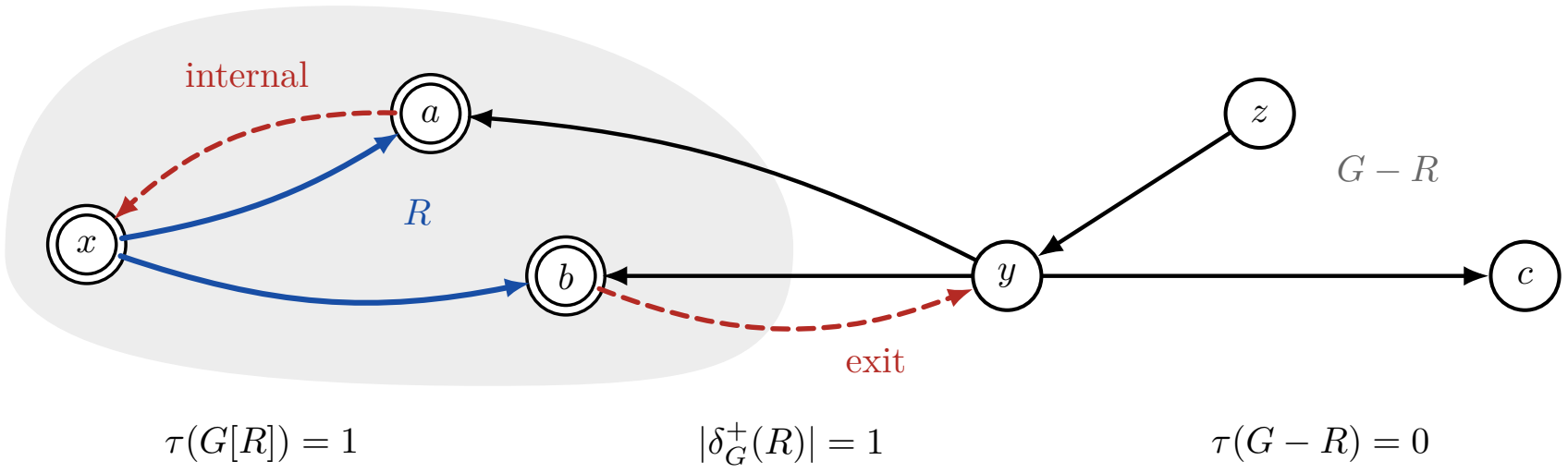

Although $R$ may contain nearly all vertices of $G$, we can begin
processing it as soon as we know the subset $Y=R\cap W$ of terminals
it contains, which we call the \emph{group} of $x$. Every
terminal reachable in $H$ from a member of $Y$ belongs to $Y$, so we
may process $Y$ first in reverse topological order of $H$, ending with
$x$, cutting all returns and outgoing paths to other remaining
terminals at each step and discarding the resulting acyclic side. In
\fig{fig:side}, for example, processing $a$, $b$, and $x$ first commits
both deletions $a\to x$ and $b\to y$ during $a$ and $b$, leaving
nothing to pay at $x$. Crucially, discarding $R$ preserves
reachability in $H$ among all surviving vertices because no path in
$H$ can enter $R$ and then leave it.

Unlike the linear-time algorithm~\cite{LRS}, where nested reachable
sides are computed in the known input graph, the nested sides
associated with prefixes of a reverse topological order here live
inside the \emph{unknown} DAG $H$. We therefore need two applications
of important separators, one to cut off a single sink terminal and a
second to identify the terminals of a larger side before committing to
any deletions.

\subsection{Canonical cuts and group identification}\label{sec:two-uses}

Consider first a single terminal $w$ that is a \emph{sink} among the
current terminals, meaning it reaches no other current terminal in
$H$. Following Xiong and Xiao~\cite[Lemma~12]{XX}, we temporarily
split $w$ into a source $w^+$ carrying its outgoing arcs and a sink
$w^-$ carrying its incoming arcs, with no connecting arc between them.
A single cut separating $w^+$ from $w^-$ and all other current
terminals then destroys both outgoing paths to other terminals and
return paths to $w$ itself, as illustrated in
\fig{fig:two-extremes}(b). After deleting the cut and undoing the
split, no cycle can lie on the side reachable from $w$, so that entire
side can be discarded (formalized in \sref{sec:op}). Note also that
when every terminal in a subproblem is a sink, they can be cut off in
any order without guessing a permutation.

When processing a single sink $w$, the standard important-separator
exchange argument guarantees that we can replace the cut of an optimal
solution $Q$ around $w$ by an important separator without losing
feasibility or increasing the size of the solution. Branching only on
important separators at each sink therefore suffices, and if we already
knew the order of the sinks, all cuts across the entire execution would
cost only $O(h+k)$ binary choices in total.

There is, however, a subtle catch once we try to plan ahead and process
a whole group of terminals defined by $H=G-Q$. Each time the exchange
argument pushes a cut at the current sink $w$, it can switch us from
$Q$ to a \emph{different} optimum $Q'$. While $Q'$ is still a valid
minimum solution, switching optimums alters the hidden DAG and can
invalidate the reachability relation we were relying on for other
terminals.

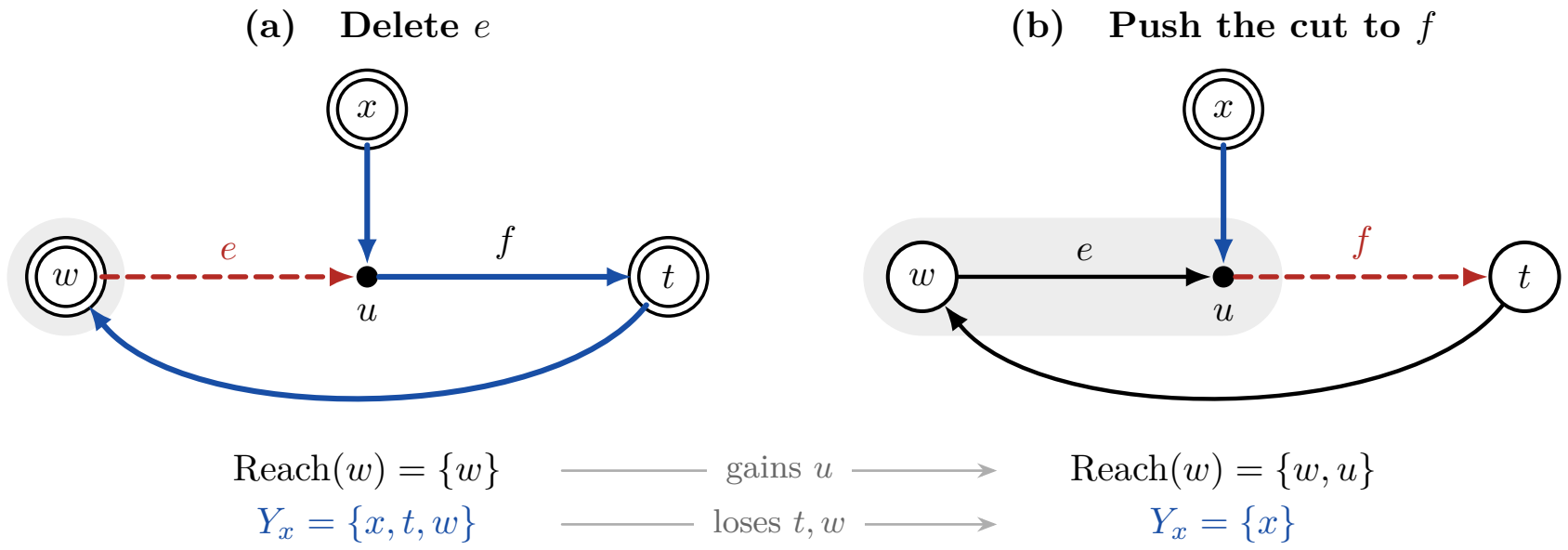
\begin{figure}[htbp]
\centering
\begin{tikzpicture}[scale=0.75, transform shape]
 \foreach \i/\shift in {0/0,1/8.13}{
  \begin{scope}[xshift=\shift cm]
    \ifnum\i=0
      \node[panel] at (3.47,3.64) {(a)\quad Delete $e$};
      \path[region] (.61,1.28) circle (.56);
    \else
      \node[panel] at (3.47,3.64) {(b)\quad Push the cut to $f$};
      \path[region] (.61,.72)--(3.47,.72) arc[start angle=-90,end angle=90,radius=.56]
                    --(.61,1.84) arc[start angle=90,end angle=270,radius=.56]--cycle;
    \fi
    \node[picked] (x) at (3.47,2.87) {$x$};
    \node[point,label={[label distance=.4pt]below:$u$}] (u) at (3.47,1.28) {};
    \ifnum\i=0
      \node[picked] (w) at (.61,1.28) {$w$};
      \node[picked] (t) at (6.33,1.28) {$t$};
      \draw[gone] (w)--node[edge label,above=3pt,text=warm] {$e$} (u);
      \draw[flow] (u)--node[edge label,above=3pt] {$f$} (t);
      \draw[flow] (t) to[out=-128,in=-52,looseness=.71] (w);
    \else
      \node[term] (w) at (.61,1.28) {$w$};
      \node[term] (t) at (6.33,1.28) {$t$};
      \draw[arc] (w)--node[edge label,above=3pt] {$e$} (u);
      \draw[gone] (u)--node[edge label,above=3pt,text=warm] {$f$} (t);
      \draw[arc] (t) to[out=-128,in=-52,looseness=.71] (w);
    \fi
    \draw[flow] (x)--(u);
  \end{scope}
 }
 \node at (3.47,-.56) {$\Reach(w)=\{w\}$};
 \node at (11.60,-.56) {$\Reach(w)=\{w,u\}$};
 \node[text=sea] at (3.47,-1.07) {$Y_x=\{x,t,w\}$};
 \node[text=sea] at (11.60,-1.07) {$Y_x=\{x\}$};
 \draw[guide,-{Stealth[length=4pt]}] (5.32,-.56)--(9.45,-.56)
   node[midway,note,fill=white,inner xsep=5pt] {gains $u$};
 \draw[guide,-{Stealth[length=4pt]}] (5.32,-1.07)--(9.45,-1.07)
   node[midway,note,fill=white,inner xsep=5pt] {loses $t,w$};
\end{tikzpicture}
\caption{\textbf{Pushing one cut changes another terminal's group.}
Only $e$ and $f$ may be deleted. Either deletion leaves $w$ a sink among the terminals, since $u$ is a
nonterminal. The side reachable from $w$
(shaded) grows, while the group of $x$ (double circles) shrinks to $\{x\}$.}\label{fig:push}
\end{figure}

\fig{fig:push} illustrates this issue. Under the optimum deleting $e$ in
panel~(a), the terminal $x$ reaches the group $\{x,t,w\}$ and $w$ is a
sink. If we start processing this group at $w$ and push its cut from $e$
to the important separator $\{f\}$ in panel~(b), we switch to a second
optimum in which $x$ reaches only $\{x\}$ and no longer reaches $t$. The
takeaway is that to commit to a group $Y$ in advance and process its
terminals recursively, we cannot afford to switch optimums at each cut.
We need a single optimum $Q$ whose cuts are \emph{already} important at
every sink along every legal order.

\paragraph{Fixing one optimum for every compatible order.}
To obtain such an optimum, we select a single canonical minimum
solution $Q$ in advance. Splitting every terminal of $G$ into incoming
and outgoing copies breaks every cycle and yields a DAG whose
topological order induces a global total order $\prec$ on the arcs of
$G$ that increases along every path between consecutive terminals
(including return paths). Comparing minimum solutions
lexicographically under $\prec$ by preferring to keep the earliest arc
on which they differ singles out a unique optimum $Q$, which deletes
$f$ rather than $e$ in \fig{fig:push}. As we prove in
\sref{sec:fixed}, whenever a sink's cut could be pushed farther at no
extra cost, every newly deleted arc would be preceded under $\prec$ by
a restored arc, contradicting the choice of $Q$. Consequently, calling
an order of $W$ \emph{compatible} with $H=G-Q$ if every terminal
follows all other terminals it reaches in $H$, this single optimum $Q$
supports important-separator branching along \emph{every} compatible
order.

\paragraph{Identifying the terminals on a side.}
Once $H$ is fixed, consider the remaining graph $J$ after earlier
sides have been discarded, and let $R$ and $Y$ be the reachable side
and terminal group of a terminal $x$ in $H\cap J$. Rather than
guessing the members of $Y$ by name at a cost of $|Y|\log h$ bits, we
attach a fresh sink $t$ to $J$ with one permitted arc $ut$ from every
current terminal $u$, and branch on important $x$--$t$ separators. The
separator consisting of the exits of $R$ together with the arcs from
$Y$ to $t$ has size $|Y|+|\dout_J(R)|$, and any important separator
dominating it preserves reachability of every member of $Y$ and thus
contains all of their arcs to $t$. Guessing one bit per terminal arc in
the dominating separator isolates $Y$ exactly, after which we discard
the temporary graph without touching $J$ or the deletion budget
(\sref{sec:findgroup}). By~\eqref{eq:overview-split} applied in $J$,
every exit counted in this $O(|Y|+|\dout_J(R)|)$ branching bound is
subsequently deleted when $Y$ is processed. Whereas~\cite{LMRSZ} pays
for important-separator replacement in the size of the solution, here
we pay for it entirely in the running time.

\subsection{Compressing reachability bounds by recursive pivoting}\label{sec:light-idea}

Unlike~\cite{LRS} (which measures progress by dropping the graph size by a constant fraction) and~\cite{LMRSZ}
(which halves the number of terminals), in an exact algorithm the raw
size of a terminal group tells us very little about how hard it is to
order. If the terminals form a directed path in $H$, choosing its
first vertex as $x$ leaves the entire rest of the path to be ordered,
whereas if $x$ has arcs to all other terminals and none of them reach
one another, the same group size leaves all other terminals free to be
processed in any order.

Instead, each recursive call operates on a \emph{closed} subset $A$ of
current terminals (meaning no member of $A$ reaches a current terminal
outside $A$ in $H$, initially $A=W$), and we measure progress by the
maximum number $D$ of terminals in $A$ reachable from any single
terminal $v\in A$. Writing $d(v)$ for this \emph{entry count}
(including $v$), any terminal $v$ reaching a distinct $u$ satisfies
$d(u)<d(v)$, so increasing order of $d(v)$ is a valid processing order
costing $\lceil\log D\rceil$ bits per terminal (and nothing when
$D=1$, since every terminal is already a sink).

\begin{figure}[htbp]
\centering
\begin{tikzpicture}[scale=0.75, transform shape]
 \node[panel] at (2.60,3.78) {(a)\quad After choosing $x$};
 \node[panel] at (10.64,3.78) {(b)\quad Decisions at threshold $\ell=3$};
 \path[region] (.10,1.49)
  .. controls (.10,2.17) and (1.38,3.09) .. (2.10,3.09)
  .. controls (2.79,3.09) and (2.84,2.31) .. (2.84,1.54)
  .. controls (2.84,.68) and (2.74,.05) .. (2.10,.05)
  .. controls (1.46,.05) and (.10,.83) .. cycle;
 \node[picked] (x) at (.69,1.50) {$x$};
 \node[picked] (a) at (2.16,2.49) {$a$};
 \node[picked] (b) at (2.16,.66) {$b$};
 \node[term] (y) at (3.98,1.50) {$y$};
 \node[term] (c) at (5.36,.66) {$c$};
 \node[term] (z) at (5.36,2.49) {$z$};
 \foreach \v in {a,b}{
   \draw[flow] (x)--(\v);
   \draw[arc,draw=stone!53,densely dotted] (y)--(\v);
 }
 \draw[arc] (z)--(y);
 \draw[arc] (y)--(c);
 \node[note] at (7.08,3.02) {Entry count};
 \node[note] at (10.70,3.02) {Reachable terminals};
 \node[note] at (14.06,3.02) {At this turn};
 \draw[guide] (6.13,2.70)--(15.20,2.70);
 \foreach \v/\d/\row in {x/3/2.20,y/4/1.28,z/5/.36}{
   \node at (7.08,\row) {$d(\v)=\d$};
 }
 \foreach \v/\col in {x/8.70,a/9.50,b/10.30}{
   \node[picked] at (\col,2.20) {$\v$};
 }
 \foreach \row in {1.28,.36}{
   \foreach \v/\col in {a/9.50,b/10.30}{
     \node[pale] at (\col,\row) {$\v$};
     \draw[stone!75,line width=.7pt] (\col-.25,\row-.25)--(\col+.25,\row+.25);
   }
 }
 \foreach \v/\col in {c/11.10,y/11.90}{
    \node[term] at (\col,1.28) {$\v$};
    \node[picked] at (\col,.36) {$\v$};
 }
 \node[picked] at (12.70,.36) {$z$};
 \foreach \row/\s/\act in {2.20/{3\ge3}/take,1.28/{2<3}/skip,.36/{3\ge3}/take}{
   \node[anchor=west] at (13.17,\row) {$\s$};
   \node[anchor=west,font=\small\sffamily] at (14.35,\row) {\act};
 }
\end{tikzpicture}
\caption{\textbf{The order stays fixed while the groups shrink.}
The scan on the graph in \fig{fig:side} starts with $D=6$ and skips
$a,b,c$. Each row shows the terminals reachable at entry. Processing
the group of $x$ removes the shaded side and the two dotted arcs, so $a,b$
are crossed out in both later rows. The scan skips $y$ because it now
reaches only itself and $c$. Both are later taken with $z$.}\label{fig:scan}
\end{figure}
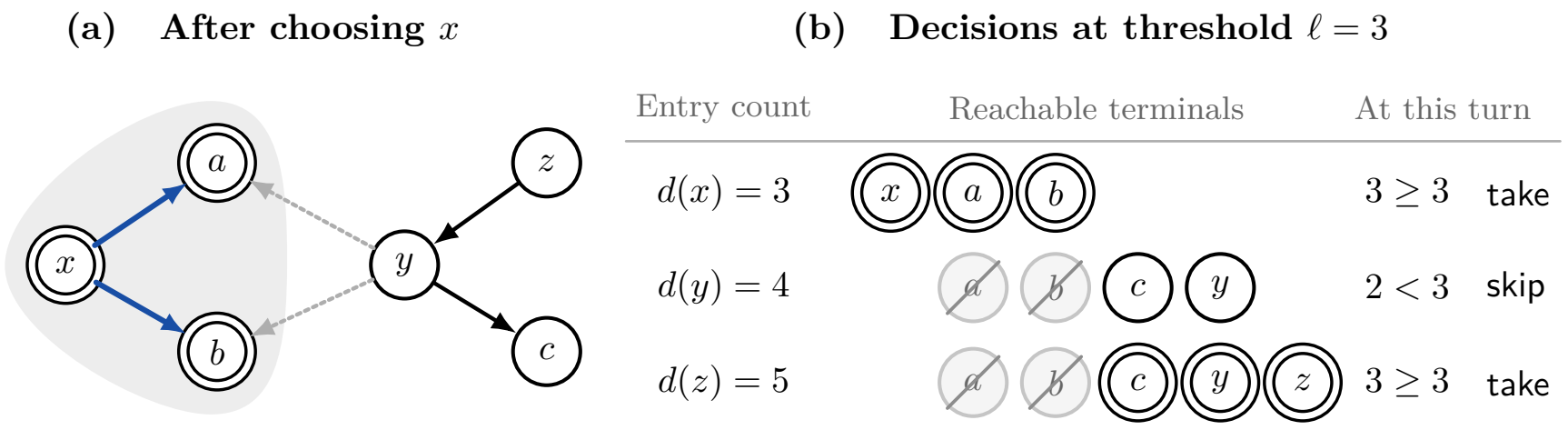

\paragraph{Pivot selection at a threshold.}
For $D>1$ and a threshold $1\le\ell\le D$, imagine scanning $A$ in
increasing order of entry count $d(v)$ (breaking ties by name),
ignoring already removed terminals and skipping any terminal that
currently reaches fewer than $\ell$ remaining terminals. Whenever a
terminal $x$ still reaches at least $\ell$ remaining terminals, we
select it as a \emph{pivot}, process its current group $Y$ ending with
$x$, and continue the scan (\fig{fig:scan}). Here, by processing $Y$ we
mean first processing its proper descendants $Y\setminus\{x\}$
recursively until $x$ becomes a sink, and then cutting off $x$ itself,
where cutting off a sink adds its separator arcs to the solution and
discards its acyclic reachable side from the graph. Once $x$ is cut off,
the entire reachable side of $Y$ has been removed.

Let us recall that this scan is purely a thought experiment used in the analysis to define
a target sequence of pivots and their groups, since the algorithm does
not know $H$ and cannot compute entry counts. To reproduce the scan's
pivots, the algorithm simply guesses the pivot subset together with the
\emph{entry} count of each pivot (using these counts only to order the
pivots, without ever guessing anything about skipped terminals such as
$y$ in \fig{fig:scan}), and then uses the second important-separator
step to recover each pivot's \emph{current} group when its turn arrives.

The scan also guarantees that every recursive subproblem shrinks in
reachability. Consider any proper descendant $u\in Y\setminus\{x\}$ of
a pivot $x$. Because $u$ had a smaller entry count than $x$ and was
still remaining when $x$ was reached, the scan must have visited and
skipped $u$ earlier, meaning that $u$ reached fewer than $\ell$
remaining terminals at that moment. Since $H$ is fixed and vertices are
only discarded, $u$ still reaches fewer than $\ell$ remaining terminals
now, and the same holds for every terminal left in the final remainder
of $A$. Thus every recursive subproblem is closed and has its
reachability bound reduced to $\ell$ (proved in \sref{sec:scan}).

\paragraph{Choosing the threshold.}
At a fixed recursion depth, the pivot groups discard disjoint sides,
so their terminal counts sum to at most $h$ and their exit costs sum
to at most $k$, while each pivot accounts for at least $\ell$
terminals. The total number of binary choices across \emph{all} calls
at this depth is therefore at most
\[
 \underbrace{h}_{\text{guess pivots}}
 +\underbrace{\frac{h}{\ell}\lceil\log D\rceil}_{\text{order pivots}}
 +\underbrace{O(h+k)}_{\text{find groups}}.
\]
Setting $\ell=\lceil\log D\rceil$ balances the first two terms so that
every pivot pays for its own position in the order, reducing $D$ to
$\lceil\log D\rceil$ at a total cost of $O(h+k)$ binary choices for
the entire depth. Where halving would require $\lceil\log h\rceil$
rounds, this reduction requires only $\ls h$ rounds. Starting from
$D=h=k+1$, a single round followed by explicit counts already achieves
an $O(k\log\log k)$ exponent, and iterating until $D=1$ yields
$O(k(1+\ls k))$ binary choices overall (including the $O(k)$ choices
for the actual cuts). Truncating every branch at this global choice
bound guarantees that a successful branch survives whenever a solution
exists.

The remainder of the paper (\sref{sec:alg}) develops this overview
formally, beginning in \sref{sec:sides} with the structural
decomposition of an optimum along closed terminal sets.

\section{The algorithm}\label{sec:alg}

We now present the complete compression algorithm, prove its correctness
and branching bounds, and derive our linear-time algorithms for DFVS and
\dfas{}.

\subsection{Decomposing an optimum along closed terminal sets}\label{sec:sides}

We start with the first step of \sref{sec:overview}, namely decomposing
an arbitrary minimum solution $Q$ along closed terminal sets. Everything
in this subsection holds for \emph{every} optimum, because we only need
to choose among optimums in \sref{sec:canonical} when we recover cuts by
branching on important separators. To justify discarding a reachable
side, we establish both its exact cost and the reachability relation
left on the remaining graph.

Fix a feasible compression instance $(G,W,k)$ and a minimum permitted
feedback arc set $Q$. Let $H=G-Q$, and for any subset $P\subseteq W$
define
\begin{equation}\label{eq:state}
 R_P=\Reach_H(P),\qquad C(P)=\{e\in Q:\tail(e)\in R_P\}.
\end{equation}

\begin{definition}An ordering of $W$ is \emph{compatible} with $H$ if every terminal
appears after all other terminals it reaches in $H$, and a subset
$P\subseteq W$ is \emph{closed} if $R_P\cap W=P$.
\end{definition}

 The closed subsets
are precisely the prefixes of compatible orders. Every prefix of a
compatible order is closed by definition, and conversely, given a
closed set $P$, ordering first $P$ and then $W\setminus P$ in reverse
topological order of $H$ yields a compatible order with prefix $P$.

For any digraph $J$ with designated permitted arcs, let $\opt(J)$
denote the minimum size of a permitted feedback arc set of $J$ (with
$\opt(J)=\infty$ if none exists), where all subgraphs inherit the arc
designations of their host graph.

\begin{lemma}\label{lem:split}
Let $R\subseteq V(G)$ have no outgoing arc in $H$. Then
$\opt(G)=\opt(G[R])+|\dout_G(R)|+\opt(G-R)$.
No arc of $Q$ enters $R$, and the restrictions of $Q$ to $G[R]$
and $G-R$ are minimum permitted feedback arc sets in the respective
graphs.
\end{lemma}
\begin{proof}
Every arc leaving $R$ in $G$ belongs to $Q$, and $Q$ must also hit all
cycles contained in $G[R]$ and all cycles contained in $G-R$, so $|Q|$
is at least the stated sum. Conversely, deleting the exits of $R$
together with a minimum permitted feedback arc set in each of the two
induced subgraphs destroys every directed cycle, because any cycle
meeting both sides must use an exit of $R$. Equality therefore holds
and accounts for every arc of $Q$, which yields both the absence of
arcs of $Q$ entering $R$ and the optimality of the two restrictions.
\end{proof}

Applying Lemma~\ref{lem:split} to $R_P$ shows that $C(P)$ consists of
all exits of $R_P$ together with a minimum solution inside $R_P$. In
$G-C(P)$, the set $R_P$ therefore induces exactly $H[R_P]$ and has no
outgoing arc, so every remaining cycle lies entirely in $G-R_P$.
Moreover, no path between vertices outside $R_P$ can enter $R_P$ in
either $G-C(P)$ or $H$, since it would then have to leave $R_P$.

\subsubsection{Successive closed sets and terminal groups}\label{sec:group}

Suppose the terminals of a closed set $P$ have been processed and
$R_P$ has been discarded. Write
\[
 J=G-R_P,\quad U=W\setminus P,\quad Q_J=Q\cap E(J),\quad
 H_J=J-Q_J=H-R_P.
\]
Here $J$ is the current graph and $U$ is its set of remaining
terminals. Every cycle of $J$ meets $U$, and reachability in $H_J$
between vertices of $J$ agrees with their reachability in $H$. For a
subset $A\subseteq U$, we write $R_J(A)=\Reach_{H_J}(A)$, where the
subscript $J$ records which vertices remain and reachability is taken
after deleting $Q_J$. We call $A$ \emph{closed} among the current
terminals in $H_J$ if $R_J(A)\cap U=A$.

\begin{lemma}\label{lem:successive}
Let $A\subseteq U$ satisfy $R_J(A)\cap U=A$. Then $P\cup A$ is closed,
$R_{P\cup A}$ is the disjoint union of $R_P$ and $R_J(A)$, and
$C(P\cup A)\setminus C(P)$ consists exactly of the arcs of $Q_J$
with tail in $R_J(A)$.
\end{lemma}
\begin{proof}
Every path in $H$ from $A$ to a vertex outside $R_P$ avoids $R_P$,
which implies that $R_{P\cup A}$ is the disjoint union of $R_P$ and
$R_J(A)$, and intersecting with $W$ shows that $P\cup A$ is closed.
By~\eqref{eq:state}, the arcs in $C(P\cup A)\setminus C(P)$ are
precisely the arcs of $Q$ whose tails lie in $R_J(A)$, and all of
these arcs belong to $J$ because no arc of $Q$ enters $R_P$ by
Lemma~\ref{lem:split}.
\end{proof}

For a current terminal $x\in U$, write
\begin{equation}\label{eq:group}
 R_x=R_J(\{x\}),\qquad Y_x=R_x\cap U,\qquad B_x=\dout_J(R_x),
\end{equation}
where $R_x$, $Y_x$, and $B_x$ always refer to the current graph $J$ at
the moment $x$ is chosen, and call $Y_x$ the \emph{group} of $x$. The
next lemma shows that $Y_x$ can be processed immediately after $P$,
ending with $x$, and expresses the exact deletion cost of doing so.

\begin{lemma}
\label{lem:charge}
For every $x\in U$, any compatible prefix with terminal set $P$ extends
to a compatible order of $W$ in which $Y_x$ comes next, ending with
$x$. Its side is $R_x$, and $C(P\cup Y_x)\setminus C(P)$ contains
$B_x$ and has size $\opt(J[R_x])+|B_x|$.
\end{lemma}

\begin{proof}
Every vertex reachable in $H_J$ from a member of $Y_x$ belongs to
$R_x$, while $x\in Y_x$ reaches all of $R_x$. Hence $R_J(Y_x)=R_x$, so
$Y_x$ is closed in $H_J$. Extending the given prefix by ordering first
the members of $Y_x$ and then the remaining terminals in reverse
topological order of $H_J$ yields a compatible order of $W$ by the
closure of $P$ and $Y_x$, with $x$ appearing last in $Y_x$ because it
reaches every other member. By Lemma~\ref{lem:successive}, the
additional deletions in $C(P\cup Y_x)\setminus C(P)$ are precisely the
arcs of $Q_J$ whose tails lie in $R_x$. Since $Q_J$ is optimal in $J$
by Lemma~\ref{lem:split}, applying Lemma~\ref{lem:split} in $J$ to
$R_x$ yields the claimed size $\opt(J[R_x])+|B_x|$ and confirms that
$B_x$ is included.
\end{proof}

Separating the cost of processing $Y_x$ into internal deletions
$\opt(J[R_x])$ and boundary exits $|B_x|$ is important for our
accounting. In \fig{fig:side}, for instance, the exit $b\to y$ helps
us identify the group, whereas the internal arc $a\to x$ is needed
only to make the reachable side acyclic. Indeed, even when $x$ reaches
the entire graph and $B_x$ is empty, processing $Y_x$ may still spend
the full budget inside $R_x$.

\subsection{Separator subroutines and the canonical optimum}\label{sec:canonical}

We now turn to the second step of \sref{sec:overview}, developing the
important-separator subroutines and the canonical optimum that supports
them. Throughout, the recursive calls share the current graph $J$, its
terminal set $U$, and the set $C$ of arcs already deleted, initialized to
$J=G$, $U=W$, and $C=\emptyset$. On every branch that processes all
terminals within budget, $C$ will form a valid solution, while to show
that some branch succeeds whenever a solution exists, we will arrange
that $C=C(P)$ after each prefix $P$ along one branch.

Important separators are used in two distinct ways. First, they allow us
to cut off an acyclic side containing a single terminal, and second, they
enable us to identify all terminals on a larger reachable side before
committing to any of its deletions.

\subsubsection{Branching on important separators}\label{sec:tree}

For a given budget $a$, both uses rely on the following branching tree,
whose proof also tracks the work performed along a single branch, which
will matter later for achieving linear dependence on the input size.

\begin{lemma}\label{lem:branch}
Given a digraph of size $N$, a source $s$, a target set $T$ avoiding
$s$ and a budget $a\ge 0$, there is a binary branching algorithm of
depth at most $2a$ whose successful branches return $s$--$T$ separators
of size at most $a$. Every important $s$--$T$ separator of size at most
$a$ occurs on some successful branch. Following one branch takes
$O((a+1)^2 N)$ time and polynomial space.
\end{lemma}
\begin{proof}
We first describe the branching procedure and bound the depth of its
search tree, and then show by induction that for every separator of size
at most $a$ some branch returns a separator dominating it.

Given the current network and budget $a$, we assign capacity $1$ to each
permitted arc and capacity $a+1$ to each permanent arc, and we add a
common sink with an arc of capacity $a+1$ from each target in $T$ to
this sink. We compute the minimum cut value $\lambda$ by finding
augmenting paths, stopping and rejecting as soon as the flow exceeds
$a$. If $\lambda=0$, the algorithm returns the empty set. Otherwise, let
$M$ be the largest \emph{reachable} source side of a minimum cut, where
a side is reachable if every vertex in it can be reached from $s$ within
that side.

To compute $M$, we first collect all vertices from which the common sink
cannot be reached in the residual network of a maximum flow. Because no
residual arc leaves this set and it contains every minimum-cut source
side, it is the largest such side. Retaining only the vertices reachable
from $s$ inside this set in the original network creates no arc from the
retained part to the discarded part, so the cut value remains $\lambda$
while every reachable minimum-cut source side is preserved, yielding $M$.

We then pick the first arc $e\in\dout(M)$ in a fixed input order and
branch into two recursive calls.
\begin{enumerate}[label=\arabic*.,leftmargin=1.8em]
\item Delete $e$, decrease the budget by one, and add $e$ to the
separator returned by the recursive call.
\item Make $e$ and all arcs internal to $M$ permanent, and recurse
with the same budget.
\end{enumerate}
Every successful branch clearly returns a permitted separator within
budget. In the first branch, deleting $e$ decreases the old minimum cut
by one and decreases any cut by at most one. Moreover, after resetting the
capacities for budget $a-1$, any cut using a permanent arc has capacity
at least $a>\lambda-1$, so the new minimum cut value is $\lambda-1$. In
the second branch, every feasible reachable side must contain both $M$
and the head of $e$, so a cut of value $\lambda$ would contradict the
maximality of $M$. Thus the potential $2a-\lambda$ decreases by at least
one at each continuing step. Since $2a-\lambda\ge 1$ whenever
$0<\lambda\le a$, even a final step that leads to rejection fits within
$2a$ branching steps.

We now prove by induction on $2a-\lambda$ that for every separator $F$
of size at most $a$, some branch returns a separator dominating $F$. The
case $\lambda=0$ is immediate. Otherwise, write $R=R(F)$ and let $c$
denote cut capacity. Every arc leaving $R$ belongs to $F$, so
$c(R)\le |F|$ even if $F$ contains redundant arcs. Since $M\cap R$
contains $s$ and avoids all targets, submodularity of directed cut
capacity gives
\[
 c(M\cup R)\le c(M)+c(R)-c(M\cap R)
              \le \lambda+|F|-\lambda=|F|.
\]
All vertices of $M\cup R$ are reachable from $s$ within the union, so
$F'=\dout(M\cup R)$ is a permitted separator dominating $F$. If
$e\in F'$, we apply the induction hypothesis to $F'\setminus\{e\}$ in
the first branch, and adding $e$ to the returned separator in the
original graph leaves its reachable side unchanged. If $e\notin F'$,
then $F'$ avoids every arc made permanent in the second branch, so the
induction hypothesis applies there to $F'$ itself.

Finally, if $F$ is important, any separator dominating it has the same
reachable side and must contain all arcs leaving that side. Because these
arcs are precisely $F$ by minimality, the size bound forces equality. At
each node of the search tree, at most $a+1$ augmentations and a constant
number of linear-time graph searches suffice, giving the claimed running
time and space bounds.
\end{proof}

Using this branching tree, we write $\FindSep(s,T)$ for the operation
that guesses $a$ in unary (as $a$ ones followed by a zero) and follows
one branch of Lemma~\ref{lem:branch} with budget $a$, rejecting the
current branch of the whole algorithm if the search fails. Finding a
particular important separator of size $a$ therefore takes at most
$3a+1$ binary choices, and if we instead guess an upper bound $a$ on the
size of the desired separator, the cost remains at most $3a+1$ choices
even when the returned separator is smaller.

\subsubsection{The subroutine \texorpdfstring{$\CutOff$}{CutOff}}\label{sec:op}

To expose return paths to a terminal $w\in U$, the operation $\CutOff(w)$
temporarily splits $w$ in $J$ into a source $w^+$ carrying its outgoing
arcs and a sink $w^-$ carrying its incoming arcs, with any loop at $w$
becoming an arc from $w^+$ to $w^-$ and no connecting arc between the
two copies. It then runs
\[
     \FindSep\bigl(w^+,(U\setminus\{w\})\cup\{w^-\}\bigr),
\]
undoes the split, deletes the returned arcs, and adds them to $C$.
Finally, $\CutOff(w)$ discards the side now reachable from $w$ by
replacing $J$ with the subgraph induced by the remaining vertices,
removes $w$ from $U$, and rejects if $|C|>k$. Notice that even inside a
recursive call focused on a smaller subset of terminals, we still
include \emph{all} other current terminals as targets, which guarantees
the following soundness property.

\begin{lemma}\label{lem:sound}
On every branch, after each call to $\CutOff(w)$ that completes
without rejection, the discarded side contains $w$ as its only current
terminal and every cycle of $G-C$ is contained in the new current
graph. In particular, any branch that processes all terminals within
budget gives a permitted feedback arc set.
\end{lemma}
\begin{proof}
Initially every cycle lies in $J=G$. Suppose the assertion holds before
a cut. After the cut, $w$ can neither reach another current terminal nor
return to itself in the current graph. Any cycle on its reachable side
would have to meet $U$ because every cycle of $J$ meets $U$, yet the
only possible terminal there is $w$, contradicting the absence of a
return path. Because no arc leaves this side after the cut, no cycle can
cross from it to the other side either, and both properties are
preserved by all subsequent deletions. Once all terminals have been
processed, the remaining graph is a subgraph of $G-W$ and is therefore
acyclic.
\end{proof}

\subsubsection{A canonical optimum for all compatible orders}\label{sec:fixed}

As illustrated in \fig{fig:push}, a branch that cuts off a larger side
at one sink can alter the reachable groups of other terminals. To ensure
that our search stays on a single optimum whose cuts match the intended
sides, we now specify which minimum solution $Q$ to use in
\sref{sec:sides}. We first split \emph{all} terminals of the original
graph $G$ into incoming and outgoing copies with no arc between them,
which leaves an acyclic graph because every cycle of $G$ meets $W$.
Fixing a topological order of this split graph and ordering the arcs by
the positions of their tails (breaking ties arbitrarily) yields a total
order $\prec$ on the arcs of $G$ under which the arcs along any path
from a terminal to the next terminal, including a return path to the
same terminal, appear in increasing order.

We choose $Q$ to be the minimum permitted feedback arc set whose
incidence vector in $\prec$ is lexicographically least (with $0<1$), so
that at the first difference we prefer the solution that keeps the arc.
For every closed set $P$, the restriction $Q_J$ inherits this same
preference among minimum solutions in $J=G-R_P$, because keeping $C(P)$
fixed, any improvement in $J$ would yield an improvement in $G$ by
Lemma~\ref{lem:split} (using the order $\prec$ inherited from $G$
throughout).

\begin{lemma}
\label{lem:canonical}
Fix the lexicographically least minimum solution $Q$ in the arc order
above. Let $P$ be any closed set, $J=G-R_P$ and $U=W\setminus P$.
For every $w\in U$ that reaches no other member of $U$ in $H_J$,
the set $S=C(P\cup\{w\})\setminus C(P)$ is an important separator
for $\CutOff(w)$. Moreover, every separator for $\CutOff(w)$
contained in $Q_J$ contains $S$.
\end{lemma}
\begin{proof}
By Lemma~\ref{lem:successive}, $S$ consists of the arcs of $Q_J$ with
tail in $R_w=\Reach_{H_J}(w)$. Every path from $w$ in $J-S$ lies in
$H_J$, because the first arc of $Q_J$ on any other path would already
have its tail in $R_w$, while conversely all paths in $H_J$ survive.
Thus $S$ cuts off precisely $R_w$, and since $w$ reaches no other
terminal in the DAG $H_J$, $S$ is a valid separator in the split graph.

Let $K$ be an important separator dominating $S$ in the split graph, and
write $R(S)$ and $R(K)$ for their reachable sides from $w^+$, so that
$R(S)\subseteq R(K)$ and $|K|\le |S|$. We first check that
\[
                      Q'=(Q_J\setminus S)\cup K
\]
is a feedback arc set in $J$. Otherwise, a surviving cycle would have to
use some restored arc $e\in S\setminus K$, whose tail lies in $R(S)$
and hence in $R(K)$ (identifying $w$ with $w^+$ on the reachable side).
However, after deleting $K$ and undoing the split, the side reachable
from $w$ is acyclic and has no exit by the argument of
Lemma~\ref{lem:sound}, so no cycle can use $e$. Moreover, any strict
decrease in size or any overlap between $K$ and $Q_J\setminus S$ would
make $Q'$ strictly smaller than $Q_J$, forcing $|K|=|S|$ and
$K\cap(Q_J\setminus S)=\emptyset$.

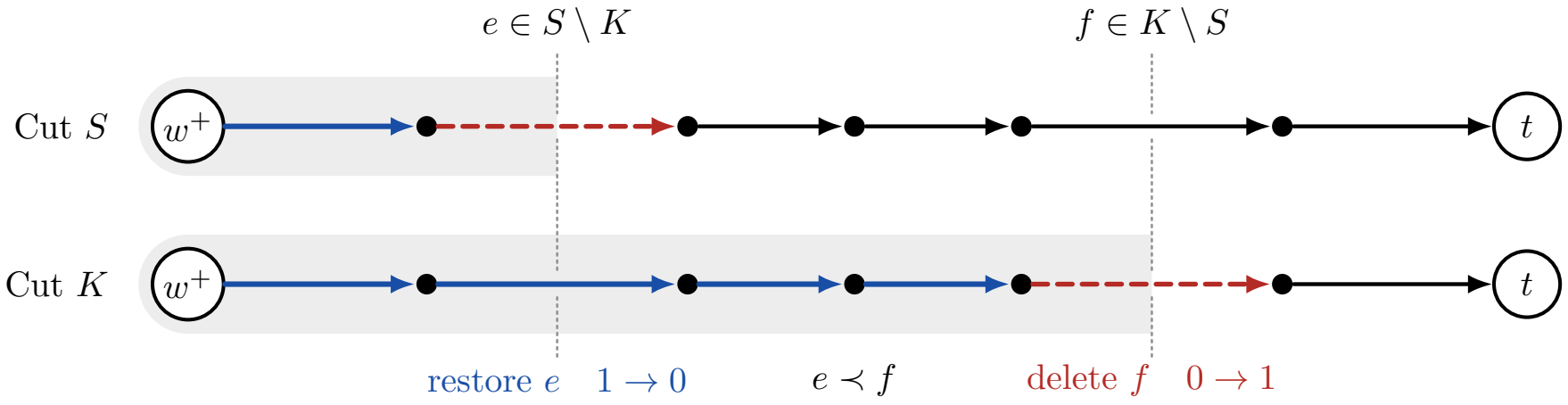
\begin{figure}[htbp]
\centering
\begin{tikzpicture}[scale=0.75, transform shape]
 \foreach \r/\name/\endx [count=\row] in {2.23/S/5.25,.67/K/11.13}{
   \path[region] (1.60,\r-.49)--(\endx,\r-.49)--(\endx,\r+.49)
      --(1.60,\r+.49) arc[start angle=90,end angle=270,radius=.49]--cycle;
   \node[anchor=east] at (.95,\r) {Cut $\name$};
   \node[term,minimum size=20pt] (s) at (1.60,\r) {$w^+$};
   \node[term] (t) at (14.84,\r) {$t$};
   \foreach \u/\p in {a/3.96,b/6.54,c/8.19,d/9.84,g/12.42}{
     \node[point] (\u) at (\p,\r) {};
   }
   \draw[flow] (s)--(a);
   \ifnum\row=1
     \draw[gone] (a)--(b);
     \draw[arc] (b)--(c);
     \draw[arc] (c)--(d);
     \draw[arc] (d)--(g);
   \else
     \draw[flow] (a)--(b);
     \draw[flow] (b)--(c);
     \draw[flow] (c)--(d);
     \draw[gone] (d)--(g);
   \fi
   \draw[arc] (g)--(t);
 }
 \foreach \p/\lbl in {5.25/{e\in S\setminus K},11.13/{f\in K\setminus S}}{
    \draw[stone!70,line width=.5pt,densely dotted] (\p,2.94)--(\p,2.36)
          (\p,2.10)--(\p,.80) (\p,.54)--(\p,-.05);
    \node at (\p,3.23) {$\lbl$};
 }
 \node[text=sea] at (5.25,-.28) {restore $e$\quad $1\to 0$};
 \node at (8.19,-.28) {$e\prec f$};
 \node[text=warm] at (11.13,-.28) {delete $f$\quad $0\to 1$};
\end{tikzpicture}
\caption{\textbf{Every new deletion has an earlier restoration.}
The two rows show the same witness path for $f$, with its reachable
prefix shaded under each cut. Before crossing $f$ the path must leave
$R(S)$ through a restored arc $e$. Since the first terminal after $w^+$
is the target $t$ (possibly $w^-$), we have $e\prec f$. The bits show
the change from $Q_J$ to $Q'$.}\label{fig:exchange}
\end{figure}

Suppose $K\ne S$. For any newly deleted arc $f\in K\setminus S$,
minimality of $K$ gives a path in the split graph from $w^+$ to a target
that uses $f$ and no other arc of $K$. Truncating this path at its first
target keeps $f$ on the path because $K$ is a separator, and its suffix
after $f$ avoids $K$, placing the head of $f$ outside $R(K)$ and hence
outside $R(S)$. Since every exit from $R(S)$ belongs to $S$ while
$f\notin S$, the path must leave $R(S)$ strictly before traversing $f$
through a restored arc $e\in S\setminus K$, as shown in
\fig{fig:exchange}.

Because the split at $w$ and the choice of the first target exclude all
current terminals while every earlier terminal was already discarded with
its side, this witness path has no internal terminal. Moreover,
$\tail(e)\in R(S)$ whereas $\tail(f)\notin R(S)$, so $e$ and $f$ have
distinct tails and tie-breaking among arcs with a common tail never
affects $e\prec f$. This holds for every new deletion $f$, meaning the
first difference between $Q_J$ and $Q'$ keeps an arc deleted by $Q_J$,
contradicting its choice. We conclude that $K=S$, proving importance.

For uniqueness, take any $e\in S$ and restore $e$ to $H_J$, which by
minimality of $Q_J$ creates a directed cycle through $e$ containing a
terminal of $U$. Reaching the tail of $e$ from $w$ in $H_J$, traversing
$e$, and following this cycle to the first terminal encountered
(possibly $w$ itself) yields a walk to a target that meets $Q_J$ only
in $e$. Every separator contained in $Q_J$ must therefore include $e$,
as required.
\end{proof}

Applying Lemma~\ref{lem:canonical} inductively along any compatible
order yields the following state invariant.

\begin{corollary}[Following the same optimum in every compatible order]\label{cor:state}
For every compatible order there are choices in the separator search
trees that leave $C=C(P)$, $J=G-R_P$ and $U=W\setminus P$ after
each prefix $P$.
\end{corollary}
\begin{proof}
The initial state corresponds to $P=\emptyset$. At each step, for the
next terminal $w$, Lemmas~\ref{lem:canonical} and~\ref{lem:branch} allow
us to choose precisely $C(P\cup\{w\})\setminus C(P)$, which discards
$R_w$ and, by Lemma~\ref{lem:successive}, matches the difference between
the new and old sides.
\end{proof}

\subsubsection{Recovering a terminal group via \texorpdfstring{$\Group$}{FindGroup}}\label{sec:findgroup}

We may now choose a group $Y_x$ knowing that it can be processed in
full using the same optimum that defined it. To identify a candidate for
$Y_x$ without modifying $J$, $U$, or $C$, we use the operation
$\Group(x)$, analyzed in the next lemma.

\begin{figure}[htbp]
\centering
\begin{tikzpicture}[scale=0.75, transform shape]
 \foreach \i/\shift in {0/0,1/8.05}{
  \begin{scope}[xshift=\shift cm]
   \ifnum\i=0
    \node[panel] at (3.60,4.30) {(a)\quad The cut for $Y_x$};
    \path[region] (.64,1.23)--(2.60,1.23)
      arc[start angle=-90,end angle=90,radius=.64]
      --(.64,2.51) arc[start angle=90,end angle=270,radius=.64]--cycle;
   \else
    \node[panel] at (3.60,4.30) {(b)\quad The important cut and the mask};
    \path[region] (.64,1.23) .. controls (2.15,1.23) and (3.37,.02) .. (4.55,.02)
         .. controls (5.26,.02) and (5.30,.91) .. (5.30,1.87)
         .. controls (5.30,2.83) and (5.26,3.72) .. (4.55,3.72)
         .. controls (3.37,3.72) and (2.15,2.51) .. (.64,2.51)
         arc[start angle=90,end angle=270,radius=.64]--cycle;
   \fi
   \node[picked] (x) at (.64,1.87) {$x$};
   \node[picked] (a) at (2.60,1.87) {$a$};
   \node[term] (b) at (4.57,3.09) {$b$};
   \node[term] (c) at (4.57,.65) {$c$};
   \node[term,rectangle,rounded corners=1pt] (t) at (6.89,1.87) {$t$};
   \draw[flow] (x)--(a);
   \draw[arc] (b) to[bend right=16] (a);
   \draw[arc] (c) to[bend left=16] (a);
   \ifnum\i=0
     \draw[gone] (a) to[bend right=11] (b);
     \draw[gone] (a) to[bend left=11] (c);
     \draw[arc] (b)--(t);
     \draw[arc] (c)--(t);
   \else
     \draw[flow] (a) to[bend right=11] (b);
     \draw[flow] (a) to[bend left=11] (c);
     \draw[gone] (b)--coordinate[pos=.57] (bt) (t);
     \draw[gone] (c)--coordinate[pos=.57] (ct) (t);
   \fi
   \draw[gone] (a)--coordinate[pos=.51] (at) (t);
   \draw[gone] (x) .. controls (1.36,-1.44) and (6.17,-1.44) ..
       coordinate[pos=.50] (xt) (t);
   \ifnum\i=1
    \foreach \v/\val/\col in {x/1/sea,a/1/sea,b/0/stone,c/0/stone}{
     \node[draw=\col,fill=white,text=\col,rectangle,inner sep=0pt,outer sep=0pt,
        minimum size=12.2pt,font=\footnotesize\sffamily\bfseries,
        line width=.57pt] at (\v t) {\val};
    }
   \fi
  \end{scope}
 }
 \node at (3.60,-1.37) {$F=\{xt,at,ab,ac\}$};
 \node at (11.65,-1.37) {$K=\{xt,at,bt,ct\}$};
\end{tikzpicture}
\caption{\textbf{A larger reachable side at the same cost.}
In the original graph the digons force both permitted deletions $ab,ac$,
so $Y_x=\{x,a\}$ (double circles). In the temporary graph every cut
must contain $xt,at$ and meet both $abt$ and $act$. Pushing the two
exits to $t$ gives the unique important cut $K$. The bits on the four
cut arcs select $x,a$ and discard the extra candidates $b,c$.}\label{fig:mask}
\end{figure}
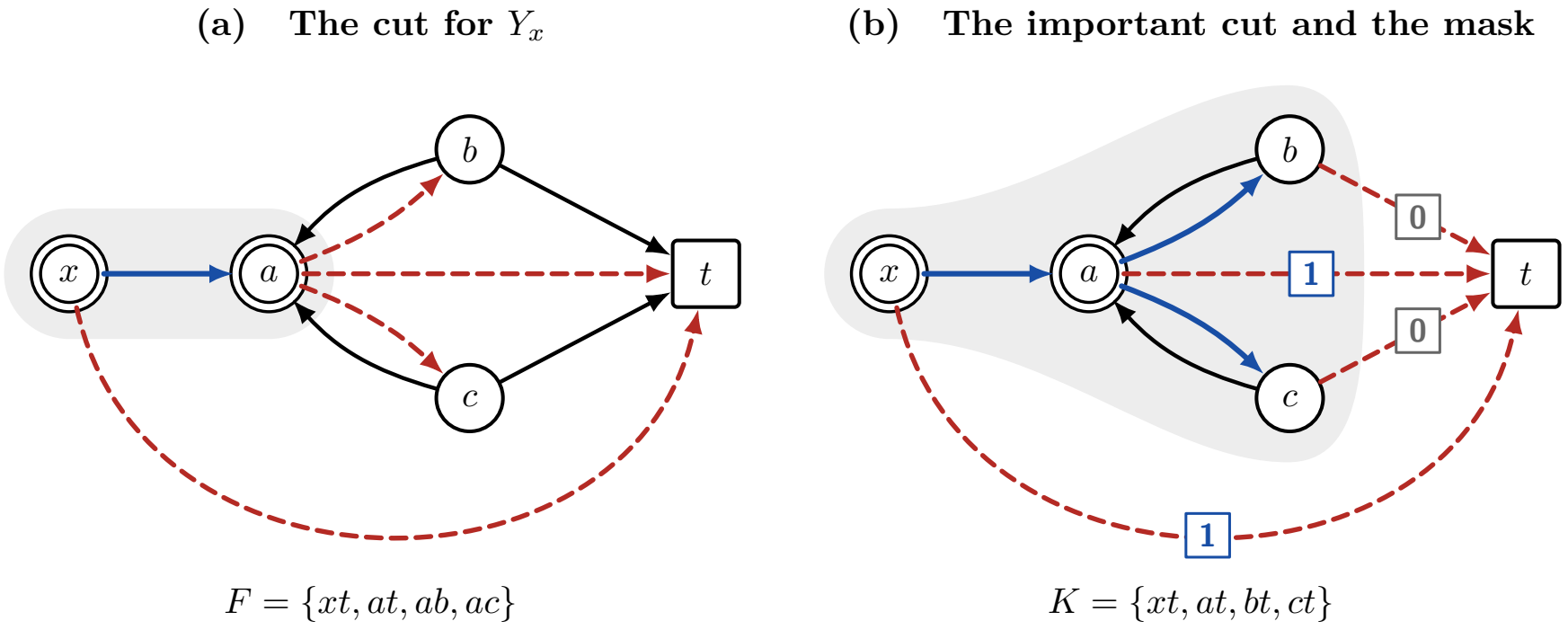

\begin{lemma}
\label{lem:identify}
Let $P$ be closed and $J=G-R_P$. Given $J$, $U=W\setminus P$ and
$x\in U$, some branch of $\Group(x)$ returns $Y_x$ using at most
$4(|Y_x|+|B_x|)+1$ binary choices.
\end{lemma}
\begin{proof}
In a temporary copy of $J$, we add a fresh sink $t$ together with one
permitted arc $ut$ for each $u\in U$, and set
\[
              F=B_x\cup\{ut:u\in Y_x\}.
\]
The side reachable from $x$ after deleting $F$ is precisely $R_x$,
because all paths in $H_J$ from $x$ survive while every exit from $R_x$
is cut, so in particular $F$ is an $x$--$t$ separator.

Let $a=|F|=|Y_x|+|B_x|$. For any important $x$--$t$ separator $K$
dominating $F$, every $u\in Y_x$ remains reachable from $x$ and hence
$ut\in K$, so
\[
              Y_x\subseteq \{u\in U:ut\in K\},\qquad |K|\le a .
\]
As \fig{fig:mask} shows, this inclusion can be strict.

To resolve the extra terminals, $\Group(x)$ runs $\FindSep(x,\{t\})$ in
the temporary graph, guesses a bit mask on the terminal arcs of the
returned separator, returns the tails of the selected arcs, and discards
the temporary graph. On the branch choosing budget $a$
and the separator $K$ above, this costs at most $3a+1$ binary choices
for the search and at most $a$ additional choices to isolate $Y_x$.
\end{proof}

Only $\CutOff$ spends the deletion budget, whereas $\Group$ costs only
branching choices, which Lemma~\ref{lem:charge} lets us bound in terms
of the terminals and deletions on the side that the group will
eventually discard.

\subsection{The recursive grouping algorithm}\label{sec:grouping}

We now turn to the third step of \sref{sec:overview}, formalizing the
recursive grouping algorithm. Given any current terminal $x$, some
branch identifies its group $Y_x$ and processes $Y_x$ with $x$ last,
following the same canonical optimum $Q$ throughout. To guarantee that
every proper descendant in $Y_x$ reaches fewer current terminals, we
first show how to plan a sequence of pivot choices using a single set of
entry counts.

\subsubsection{Pivot selection and reachability reduction}\label{sec:scan}

Consider a current graph $J=G-R_P$ for a closed set $P$, and let
$\emptyset\ne A\subseteq U$ be closed in $H_J$ with a positive integer
$D$ satisfying
\begin{equation}\label{eq:entry}
     Y_v\subseteq A \quad\text{and}\quad |Y_v|\le D
                         \qquad\text{for every }v\in A .
\end{equation}
We wish to process $A$ without processing any other current terminal.
For the analysis, define the \emph{entry counts}
\[
              d(v)=|\Reach_{H_J}(v)\cap A| \qquad (v\in A),
\]
which remain fixed as the groups shrink. At a threshold $\ell$, we call
a terminal \emph{light} if it reaches fewer than $\ell$ remaining
terminals, counting itself.

\begin{lemma}
\label{lem:pivots}
Suppose~\eqref{eq:entry} holds and let $1\le\ell\le D$ be an integer.
There exists a pivot set $X=\{x_1,\ldots,x_r\}\subseteq A$ with
$r\le \lfloor |A|/\ell\rfloor$, ordered by increasing $d(x_i)$
(breaking ties by a fixed order on $W$), such that writing
$A_i = A \setminus \bigcup_{j<i} \Reach_{H_J}(x_j)$ for $1\le i\le r+1$
and $Y_{x_i} = \Reach_{H_J}(x_i)\cap A_i$, the following hold.
\begin{enumerate}[label=(\roman*),nosep,leftmargin=*]
\item $x_i\in A_i$ and $|Y_{x_i}|\ge\ell$ for every $1\le i\le r$.
\item Every $u\in Y_{x_i}\setminus\{x_i\}$ is light in $A_i$ for every
$1\le i\le r$.
\item Every $u\in A_{r+1}$ is light in $A_{r+1}$.
\end{enumerate}
\end{lemma}
\begin{proof}
For this proof only, we keep $H_J$ fixed and maintain a working set $B$
of terminals initialized to $A$. By Lemma~\ref{lem:successive},
processing a closed group leaves reachability among the remaining
terminals unchanged, so we can simulate the effect of discarding sides
by removing only their terminals from $B$.

We scan \emph{all} members of $A$ in increasing order of $d(v)$ using
the specified tie-breaking rule, ignoring any terminal no longer in $B$.
When $x\in B$, we put $Y=\Reach_{H_J}(x)\cap B$. If $|Y|<\ell$, we skip
$x$ and leave $B$ unchanged. Otherwise, we add $x$ to $X$ and remove $Y$
from $B$. Each removed group is closed among the current terminals and
accounts for at least $\ell$ distinct members of $A$, which proves the
size bound on $X$, and restricting the scan order to $X$ reproduces the
pivot order in the statement.

Suppose now that $x$ is chosen and consider any $u\in Y\setminus\{x\}$.
Every terminal reachable from $u$ in $H_J$ is also reachable from $x$,
whereas $u$ cannot reach $x$ in the DAG $H_J$, so $d(u)<d(x)$. Because
$u$ is still in $B$ when $x$ is chosen, the scan must have visited and
skipped $u$ at its own turn, meaning that $u$ was light then, and $B$
has only shrunk since. The same reasoning applies to every member of $B$
left at the end of the scan.
\end{proof}

For each pivot $x$, the set $Y_x\setminus\{x\}$ is closed because $Y_x$
is closed and no proper descendant can reach $x$ in a DAG, while the
final remainder is closed because $A$ was closed at entry. Moreover,
every terminal in each resulting set now reaches fewer than $\ell$
remaining terminals, so~\eqref{eq:entry} holds with bound $\ell$. In
particular, when $\ell=1$, each group is a singleton and no terminal
remains, since every terminal reaches itself.

\subsubsection{The recursive procedure \texorpdfstring{$\Proc$}{Process}}\label{sec:procedure}

When $D>1$, we set the threshold to $L=\lceil\log D\rceil$, so that each
pivot accounts for at least $L$ terminals and can therefore pay for the
$L$ bits specifying its entry count while allowing every child call to
use the smaller bound $L$.

Note that only the analysis has access to $H$. The algorithm itself
guesses a pivot set $X$ and uses the guessed numbers $r_x$ solely to
order the pivots, checking at each $x$ that $x\in Y\subseteq A\cap U$
and $|Y|\ge L$ for the candidate group $Y$ without ever testing~\eqref{eq:entry}
or verifying whether $r_x=d(x)$ or $Y=Y_x$.

\medskip\noindent
\begin{minipage}{\linewidth}\small
\noindent\rule{\linewidth}{.65pt}\par
\smallskip\noindent
\textbf{Algorithm 1}\quad $\Proc(A,D)$\hfill
{\small\itshape Current graph $J$, terminals $U$, deletions $C$}
\begin{enumerate}[leftmargin=1.85em,label=\arabic*.,itemsep=2pt,topsep=4pt,parsep=0pt]
\item If $D=1$, call $\CutOff(w)$ for each $w\in A$ in fixed order
and return.
\item Put $L=\lceil\log D\rceil$. Guess $X\subseteq A$ of size at
most $\lfloor |A|/L\rfloor$ and guess $r_x\in\{1,\ldots,D\}$ for
each $x\in X$.
\item For each $x\in X$ in increasing order of $r_x$, breaking ties by
the fixed order, do the following.
\begin{enumerate}[label=(\alph*),leftmargin=1.8em,itemsep=2pt,topsep=2pt,parsep=0pt]
\item Require $x\in U$. Set $Y\gets\Group(x)$.
Require $x\in Y\subseteq A\cap U$ and $|Y|\ge L$.
\item Call $\Proc(Y\setminus\{x\},L)$, then $\CutOff(x)$.
\end{enumerate}
\item Call $\Proc(A\cap U,L)$.
\end{enumerate}
\noindent Skip empty calls. Reject a branch on any failed requirement,
failed separator search or budget violation.\\[-2pt]
\rule{\linewidth}{.45pt}
\end{minipage}\par\medskip

The algorithm begins with $\Proc(W,h)$, and all recursive calls share
$J$, $U$, and $C$, updating them only through $\CutOff$. While the local
set $A$ specifies which terminals a call is responsible for processing,
each call on $Y\setminus\{x\}$ must still cut return paths and paths to
\emph{all} other current terminals, including $x$ and the terminals
outside $Y$, which ensures that any successful branch is sound by
Lemma~\ref{lem:sound}.

\subsubsection{Existence of a successful branch}\label{sec:success}

To show completeness, it suffices to verify that one branch respects
the entry invariant and follows the pivot sequence of
Lemma~\ref{lem:pivots}.

\begin{lemma}\label{lem:schedule}
Suppose $P$ is closed, $C=C(P)$, $J=G-R_P$ and $U=W\setminus P$.
If $\emptyset\ne A\subseteq U$ and the positive integer $D$
satisfy~\eqref{eq:entry}, some branch of $\Proc(A,D)$ processes
exactly $A$ in a compatible order and leaves
$C=C(P\cup A)$, $J=G-R_{P\cup A}$ and $U=W\setminus(P\cup A)$.
Every recursive call on this branch satisfies~\eqref{eq:entry}.
\end{lemma}
\begin{proof}
We proceed by induction on $D$. When $D=1$, every terminal of $A$ is
already a sink among all current terminals, so the fixed order in line~1
succeeds by Corollary~\ref{cor:state}. For $D>1$, we choose the pivot set
$X$ of Lemma~\ref{lem:pivots} with $\ell=L$ and set $r_x=d(x)$ for each
$x\in X$, which reproduces the exact order of the pivots in the scan.

Suppose that all earlier groups have been processed as in
Corollary~\ref{cor:state}, so that the remaining set $A\cap U$ coincides
with the working set $B$ at the turn of the next pivot $x$ in the scan.
Because discarding a side preserves reachability in the optimum DAG
between remaining vertices, the group in~\eqref{eq:group} is precisely
the group chosen at $x$ in the scan, and Lemma~\ref{lem:identify} allows
$\Group(x)$ to return this set $Y$, satisfying $x\in Y\subseteq A\cap U$
and $|Y|\ge L$.

By Lemma~\ref{lem:pivots} and the closure observation following it,
$Y\setminus\{x\}$ satisfies~\eqref{eq:entry} with the smaller bound
$L<D$, so whenever it is nonempty it can be processed by induction while
preserving the required state. This leaves $x$ as a sink, allowing
Lemma~\ref{lem:canonical} to provide the desired branch for $\CutOff(x)$
and completing the argument for all pivots in $X$. Finally, the
remaining set $A\cap U$ is also closed and light, so one last
application of the induction hypothesis, if needed, completes the proof.
\end{proof}

\subsection{Branching analysis and proof of the compression theorem}\label{sec:analysis}

We now bound the number of binary choices along the successful branch
given by Lemma~\ref{lem:schedule}, using the following budget choices in
$\FindSep$. For each call to $\CutOff(w)$ we take $a=|S|$, where $S$ is
the separator of Lemma~\ref{lem:canonical}, and for each call to
$\Group(x)$ we take $a=|Y_x|+|B_x|$ as in the proof of
Lemma~\ref{lem:identify}, with both quantities evaluated in the state
at the time of the call. Bounding the total number of binary choices on
this branch allows us to truncate any branch that exceeds the bound.

\subsubsection{Branching cost per recursion level}

At any fixed depth of the recursion of $\Proc$ along the chosen branch,
the terminal sets $A$ of the calls are pairwise disjoint because each
call passes disjoint subsets of its own terminal set to its children,
and the groups found at this depth are likewise disjoint.

In any call $\Proc(A,D)$ with $D>1$, we can specify $X$ using one bit
per member of $A$ and each value $r_x-1$ using $L$ bits. By the size
bound on $X$, this requires at most $|A|+L\lfloor |A|/L\rfloor\le 2|A|$
bits per call, so the pivots and their ordering together take at most
$2h$ binary choices at this depth. \fig{fig:round} illustrates these
bit encodings for a single call.

\begin{figure}[!htbp]
\captionsetup{skip=6pt}
\centering
\begin{tikzpicture}[x=1.34cm,y=.85cm,scale=.88,transform shape,
  roundtag/.style={note,text=sea,font=\footnotesize\bfseries\sffamily,
    fill=white,inner sep=1pt}]
 \node[panel,anchor=west] at (-.85,5.35) {(a)\quad Groups taken by the pivots};
 \begin{scope}[on background layer,xshift=11mm]
  \draw[sea!53,line width=25.5pt,line cap=round,line join=round] (0.56,1.61)--(0.00,0.00) (0.56,1.61)--(1.13,0.00);
  \draw[sea!53,line width=25.5pt,line cap=round,line join=round] (4.68,3.06)--(3.55,1.61) (3.55,1.61)--(3.39,0.00) (4.68,3.06)--(4.84,0.00);
  \draw[sea!53,line width=25.5pt,line cap=round,line join=round] (5.97,4.69)--(1.94,3.58) (5.97,4.69)--(6.77,0.00);
  \draw[ice,line width=24.2pt,line cap=round,line join=round] (0.56,1.61)--(0.00,0.00) (0.56,1.61)--(1.13,0.00);
  \draw[ice,line width=24.2pt,line cap=round,line join=round] (4.68,3.06)--(3.55,1.61) (3.55,1.61)--(3.39,0.00) (4.68,3.06)--(4.84,0.00);
  \draw[ice,line width=24.2pt,line cap=round,line join=round] (5.97,4.69)--(1.94,3.58) (5.97,4.69)--(6.77,0.00);
  \draw[stone!80,line width=.62pt,rounded corners=10pt,
    dash pattern=on 2pt off 1.5pt] (8.20,-.49) rectangle (8.90,2.10);
 \end{scope}
 \begin{scope}[xshift=11mm]
 \node[term] (a) at (0.00,0.00) {$a$};
 \node[term] (b) at (1.13,0.00) {$b$};
 \node[term] (c) at (3.39,0.00) {$c$};
 \node[term] (e) at (4.84,0.00) {$e$};
 \node[term] (f) at (8.55,0.00) {$f$};
 \node[term] (g) at (6.77,0.00) {$g$};
 \node[term] (w) at (8.55,1.61) {$w$};
 \node[term] (y) at (3.55,1.61) {$y$};
 \node[picked] (p) at (0.56,1.61) {$p$};
 \node[picked] (q) at (4.68,3.06) {$q$};
 \node[term] (s) at (1.94,3.58) {$s$};
 \node[picked] (z) at (5.97,4.69) {$z$};
 \draw[arc] (w)--(f);
 \draw[arc] (y)--(c);
 \draw[arc] (p)--(a);
 \draw[arc] (p)--(b);
 \draw[arc] (q)--(y);
 \draw[arc] (q)--(e);
 \draw[arc] (s)--(c);
 \draw[arc] (s)--(p);
 \draw[arc] (z)--(s);
 \draw[arc] (z)--(g);
 \node[roundtag] at (.06,1.97) {1};
 \node[roundtag] at (5.27,2.90) {2};
 \node[roundtag] at (6.50,4.91) {3};
 \node[note,anchor=west] at (8.92,.81) {remainder};
 \end{scope}
 \begin{scope}[yshift=-5.45cm,y=.79cm]
 \node[panel,anchor=west] at (-.85,5.56) {(b)\quad The scan and the guesses, $D=8$, $L=3$};
 \node[note,anchor=east] at (1.59,4.45) {Terminal $x$};
 \node[note,anchor=east] at (1.59,3.62) {Entry count $d(x)$};
 \node[note,anchor=east] at (1.59,2.79) {At its turn};
 \node[note,anchor=east] at (1.59,1.96) {Scan};
 \node[note,anchor=east] at (1.59,1.13) {Bits for $X$};
 \node[note,anchor=east] at (1.59,0.30) {Bits for $r_x-1$};
 \draw[guide] (1.59,4.0)--(11.30,4.0);
 \draw[guide,draw=stone!55] (-.78,1.545)--(11.30,1.545);
 \node[term] at (2.10,4.45) {$a$};
 \node[font=\small] at (2.10,3.62) {$1$};
 \node[font=\small] at (2.10,2.79) {$1$};
 \node[note] at (2.10,1.96) {pass};
 \node[font=\small\ttfamily] at (2.10,1.13) {0};
 \node[term] at (2.90,4.45) {$b$};
 \node[font=\small] at (2.90,3.62) {$1$};
 \node[font=\small] at (2.90,2.79) {$1$};
 \node[note] at (2.90,1.96) {pass};
 \node[font=\small\ttfamily] at (2.90,1.13) {0};
 \node[term] at (3.70,4.45) {$c$};
 \node[font=\small] at (3.70,3.62) {$1$};
 \node[font=\small] at (3.70,2.79) {$1$};
 \node[note] at (3.70,1.96) {pass};
 \node[font=\small\ttfamily] at (3.70,1.13) {0};
 \node[term] at (4.50,4.45) {$e$};
 \node[font=\small] at (4.50,3.62) {$1$};
 \node[font=\small] at (4.50,2.79) {$1$};
 \node[note] at (4.50,1.96) {pass};
 \node[font=\small\ttfamily] at (4.50,1.13) {0};
 \node[term] at (5.30,4.45) {$f$};
 \node[font=\small] at (5.30,3.62) {$1$};
 \node[font=\small] at (5.30,2.79) {$1$};
 \node[note] at (5.30,1.96) {pass};
 \node[font=\small\ttfamily] at (5.30,1.13) {0};
 \node[term] at (6.10,4.45) {$g$};
 \node[font=\small] at (6.10,3.62) {$1$};
 \node[font=\small] at (6.10,2.79) {$1$};
 \node[note] at (6.10,1.96) {pass};
 \node[font=\small\ttfamily] at (6.10,1.13) {0};
 \node[term] at (6.90,4.45) {$w$};
 \node[font=\small] at (6.90,3.62) {$2$};
 \node[font=\small] at (6.90,2.79) {$2$};
 \node[note] at (6.90,1.96) {pass};
 \node[font=\small\ttfamily] at (6.90,1.13) {0};
 \node[term] at (7.70,4.45) {$y$};
 \node[font=\small] at (7.70,3.62) {$2$};
 \node[font=\small] at (7.70,2.79) {$2$};
 \node[note] at (7.70,1.96) {pass};
 \node[font=\small\ttfamily] at (7.70,1.13) {0};
 \node[picked] at (8.50,4.45) {$p$};
 \node[font=\small] at (8.50,3.62) {$3$};
 \node[font=\small,text=sea] at (8.50,2.79) {$3$};
 \node[note,text=sea] at (8.50,1.96) {take};
 \node[font=\small\ttfamily,text=sea] at (8.50,1.13) {1};
 \node[font=\small\ttfamily,text=sea] at (8.50,.30) {010};
 \node[picked] at (9.30,4.45) {$q$};
 \node[font=\small] at (9.30,3.62) {$4$};
 \node[font=\small,text=sea] at (9.30,2.79) {$4$};
 \node[note,text=sea] at (9.30,1.96) {take};
 \node[font=\small\ttfamily,text=sea] at (9.30,1.13) {1};
 \node[font=\small\ttfamily,text=sea] at (9.30,.30) {011};
 \node[term] at (10.10,4.45) {$s$};
 \node[font=\small] at (10.10,3.62) {$5$};
 \node[font=\small,text=warm] at (10.10,2.79) {$1$};
 \node[note] at (10.10,1.96) {pass};
 \node[font=\small\ttfamily] at (10.10,1.13) {0};
 \node[picked] at (10.90,4.45) {$z$};
 \node[font=\small] at (10.90,3.62) {$7$};
 \node[font=\small,text=sea] at (10.90,2.79) {$3$};
 \node[note,text=sea] at (10.90,1.96) {take};
 \node[font=\small\ttfamily,text=sea] at (10.90,1.13) {1};
 \node[font=\small\ttfamily,text=sea] at (10.90,.30) {110};
 \draw[warm,line width=.6pt,rounded corners=3pt] (9.74,2.5) rectangle (10.46,3.9);
 \end{scope}
\end{tikzpicture}
\caption{\textbf{One call of $\Proc(A,8)$.}
Once the groups of $p$ and $q$ are gone, $s$ reaches only itself
despite $d(s)=5$. The last two rows show the $12+3\cdot 3=21\le 2|A|$
bits in scan order.}\label{fig:round}
\end{figure}

\begin{samepage}
\setlength{\abovedisplayskip}{.5\baselineskip}
\setlength{\belowdisplayskip}{.5\baselineskip}
For each pivot $x$ at this depth, let $R_x$, $Y_x$, and $B_x$ be defined
as in~\eqref{eq:group} immediately before $\Group(x)$. By
Lemmas~\ref{lem:charge} and~\ref{lem:schedule}, the recursive work on
$Y_x\setminus\{x\}$ followed by $\CutOff(x)$ discards precisely $R_x$
and commits every arc of $B_x$. Because the next group at this depth is
identified only after that entire side has been discarded, even when two
pivots initially reach many common vertices, their sides at the moments
they are chosen are disjoint. Consequently,
\begin{equation}\label{eq:charge}
                \sum_x |Y_x|\le h,\qquad \sum_x |B_x|\le k ,
\end{equation}
and Lemma~\ref{lem:identify} bounds the total number of binary choices
spent on finding the groups at this depth by $4(h+k)$ plus one per
pivot.
\end{samepage}

\begin{figure}[htbp]
\centering
\begin{tikzpicture}[x=1.24cm,y=1cm]
 \path[region] (.46,2.05) .. controls (.46,3.60) and (1.76,4.37) .. (3.90,4.37)
       [rounded corners=4pt] --(4.50,4.37)--(4.50,1.28)--(.78,1.28)
       [sharp corners] .. controls (.51,1.28) and (.46,1.56) .. cycle;
 \path[region,fill=black!14,draw=black!40]
       (.60,2.0) .. controls (.60,2.81) and (1.03,3.13) .. (1.98,3.13)
       [rounded corners=3pt] --(2.54,3.13)--(2.54,1.46)--(.87,1.46)
       [sharp corners] .. controls (.63,1.46) and (.60,1.69) .. cycle;
 \node[text=sea] at (1.52,2.72) {$R_{t_2}$};
 \node[text=sea] at (3.31,3.71) {$R_{t_4}$};
 \foreach \i in {1,...,10}{\node[term] (v\i) at (\i,2.00) {$t_{\i}$};}
 \foreach \i [evaluate=\i as \j using int(\i-1)] in {2,...,10}{
   \draw[arc] (v\i)--(v\j);
 }
 \draw[gone] (2.21,2.2086) .. controls (4.73667,4.65047) and
      (7.26333,4.65047) .. (9.79,2.2086);
 \foreach \p in {2.54,4.50}{
    \node[circle,inner sep=0pt,minimum size=5.3pt,fill=white,
      draw=warm,line width=1.08pt] at (\p,{4.04-.1275*(\p-6)^2}) {};
 }
 \node[text=warm] at (6,4.39) {$e$};
 \node[anchor=east] at (.42,2) {$G$};
 \foreach \row/\D/\L in {.81/10/4,.04/4/2}{
    \node[anchor=east] at (.42,\row) {$D=\D,\ \ell=\L$};
 }
 \foreach \l/\r/\row in {1/4/.81,5/8/.81,1/2/.04,5/6/.04,9/10/.04}{
   \draw[sea,line width=.69pt] (\l-.39,\row+.11)--(\l-.39,\row)
     --(\r+.39,\row)--(\r+.39,\row+.11);
   \node[fill=white,inner sep=0pt,inner xsep=4pt,text=sea]
       at ({(\l+\r)/2},\row) {$Y_{t_{\r}}$};
 }
 \draw[stone,dash pattern=on 2pt off 1.7pt,line width=.6pt]
      (8.61,.92)--(8.61,.81)--(10.39,.81)--(10.39,.92);
 \node[note,fill=white,inner xsep=2pt] at (9.5,.81) {remainder};
 \foreach \i in {3,7}{\node[text=stone] at (\i,.04) {$t_\i$};}
 \foreach \i in {4,8}{\node[note] at (\i,.04) {pivot};}
\end{tikzpicture}
\caption{\textbf{Charged twice, deleted once.}
The only permitted deletion is $e=t_2t_{10}$. The solid brackets mark
pivot groups. The next depth omits the parent pivots $t_4,t_8$, leaving
$t_3$ and $t_7$ as the remainders of the first two calls. The rings show
why $e$ contributes to two searches. It leaves $R_{t_4}$ in the first
round and $R_{t_2}$ in the call on $\{t_1,t_2,t_3\}$. Only
$\CutOff(t_2)$ deletes it.}\label{fig:levels}
\end{figure}
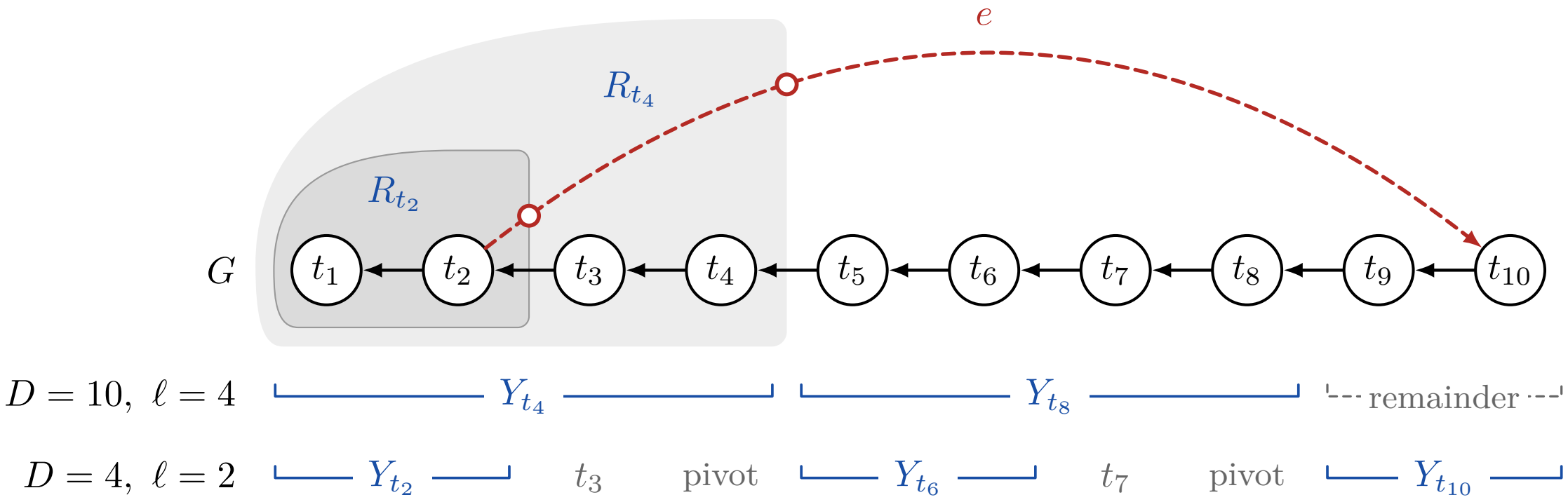

The sums in~\eqref{eq:charge} are taken at a single depth because an exit
of a side can already be an exit of a smaller side processed within it.
In \fig{fig:levels}, for instance, the same arc helps identify a group
at two different depths before it is deleted, yet it contributes to the
cost of the actual cuts only once.

\subsubsection{Completing the proof of the compression theorem}

The two remaining costs accumulate across the entire branch rather than
per depth. Because each pivot is excluded from all of its child calls
and is processed exactly once, the extra binary choice per pivot costs
at most $h$ in total. Similarly, the $h$ calls to $\CutOff$ commit at
most $k$ arcs altogether, so with the chosen budgets their separator
searches take at most $h+3k$ binary choices, including one bit for each
call whose cut is empty.

\begin{figure}[htbp]
\centering
\begin{tikzpicture}[scale=0.805, transform shape,
  dot/.style={circle,fill=ink,inner sep=1.27pt},
  piv/.style={circle,fill=sea,draw=ink,line width=.55pt,inner sep=0pt,minimum size=8.5pt},
  small/.style={-{Stealth[length=3.4pt,width=2.9pt]},draw=ink,line width=.55pt},
  fan/.style={-{Stealth[length=3.4pt,width=2.9pt]},draw=sea,line width=.7pt},
  old/.style={-{Stealth[length=3.4pt,width=2.9pt]},draw=stone!82,line width=.55pt,dash pattern=on 1.6pt off 1.3pt},
  child/.style={fill=ice,draw=sea!53,line width=.55pt,rounded corners=3pt},
  residue/.style={draw=stone!77,line width=.6pt,dash pattern=on 1.7pt off 1.4pt,
    rounded corners=3pt},
  nextcall/.style={draw=sea,line width=1.15pt,rounded corners=3pt},
  zoom/.style={-{Stealth[length=4.5pt,width=4pt]},sea!87,line width=.7pt},
  bound/.style={font=\small,inner sep=0pt},
  size/.style={font=\small,inner sep=0pt}]
 \foreach \shiftx/\Dval/\Lval/\num/\restsize in
     {0/{2^{100}}/100/99/{h{-}300},3.90/100/7/21/33}{
   \begin{scope}[shift={(\shiftx,0)}]
    \draw[ink,line width=.7pt,rounded corners=6pt] (0,0) rectangle (3.6,2.55);
    \node[bound] at (1.80,2.94) {$D=\Dval$, $L=\Lval$};
    \foreach \i/\xx in {0/.55,1/1.50,2/2.45}{
      \node[piv] (x\i) at (\xx,2.05) {};
      \draw[child] (\xx-.40,.22) rectangle (\xx+.40,1.37);
      \node[size] at (\xx,.795) {$\num$};
      \draw[fan,shorten <=.6pt] (x\i)--(\xx,1.39);
    }
    \draw[old,shorten <=.6pt] (x1)--(.75,1.39);
    \draw[old,shorten <=.6pt] (x2)--(1.70,1.39);
    \draw[residue] (2.97,.22) rectangle (3.46,1.37);
    \ifnum\num=99
      \node[size,rotate=90,font=\footnotesize] at (3.215,.795) {$\restsize$};
    \else
      \node[font=\footnotesize,inner sep=0pt] at (3.215,.795) {$\restsize$};
    \fi
    \draw[nextcall] (.15,.22) rectangle (.95,1.37);
    \draw[zoom] (.55,.20) to[out=-60,in=-120] (4.40,-.03);
   \end{scope}
 }
 \begin{scope}[shift={(7.80,0)}]
  \draw[ink,line width=.7pt,rounded corners=6pt] (0,0) rectangle (3.6,2.55);
  \node[bound] at (1.80,2.94) {$D=7$, $L=3$};
  \node[piv] (x0) at (0.55,2.05) {};
  \node[piv] (x1) at (1.50,2.05) {};
  \node[piv] (x2) at (2.45,2.05) {};
  \draw[child] (0.15,.22) rectangle (0.95,1.37);
  \node[dot] (d00) at (0.28,1.13) {};
  \node[dot] (d01) at (0.60,1.20) {};
  \node[dot] (d02) at (0.82,0.87) {};
  \node[dot] (d03) at (0.41,0.55) {};
  \node[dot] (d04) at (0.69,0.39) {};
  \draw[small,shorten <=1.4pt,shorten >=1.4pt] (d00)--(d03);
  \draw[small,shorten <=1.4pt,shorten >=1.4pt] (d01)--(d02);
  \draw[fan,shorten <=.6pt,shorten >=1.4pt] (x0)--(d00);
  \draw[fan,shorten <=.6pt,shorten >=1.4pt] (x0)--(d01);
  \draw[fan,shorten <=.6pt,shorten >=1.4pt] (x0)--(d04);
  \draw[child] (1.10,.22) rectangle (1.90,1.37);
  \node[dot] (d10) at (1.23,1.13) {};
  \node[dot] (d11) at (1.55,1.20) {};
  \node[dot] (d12) at (1.77,0.87) {};
  \node[dot] (d13) at (1.36,0.55) {};
  \node[dot] (d14) at (1.64,0.39) {};
  \draw[small,shorten <=1.4pt,shorten >=1.4pt] (d10)--(d13);
  \draw[small,shorten <=1.4pt,shorten >=1.4pt] (d11)--(d12);
  \draw[fan,shorten <=.6pt,shorten >=1.4pt] (x1)--(d10);
  \draw[fan,shorten <=.6pt,shorten >=1.4pt] (x1)--(d11);
  \draw[fan,shorten <=.6pt,shorten >=1.4pt] (x1)--(d14);
  \draw[child] (2.05,.22) rectangle (2.85,1.37);
  \node[dot] (d20) at (2.18,1.13) {};
  \node[dot] (d21) at (2.50,1.20) {};
  \node[dot] (d22) at (2.72,0.87) {};
  \node[dot] (d23) at (2.31,0.55) {};
  \node[dot] (d24) at (2.59,0.39) {};
  \draw[small,shorten <=1.4pt,shorten >=1.4pt] (d20)--(d23);
  \draw[small,shorten <=1.4pt,shorten >=1.4pt] (d21)--(d22);
  \draw[fan,shorten <=.6pt,shorten >=1.4pt] (x2)--(d20);
  \draw[fan,shorten <=.6pt,shorten >=1.4pt] (x2)--(d21);
  \draw[fan,shorten <=.6pt,shorten >=1.4pt] (x2)--(d24);
  \draw[residue] (3.00,.22) rectangle (3.42,1.37);
  \node[dot] (r0) at (3.10,1.20) {};
  \node[dot] (r1) at (3.28,0.84) {};
  \node[dot] (r2) at (3.13,0.39) {};
  \draw[small,shorten <=1.4pt,shorten >=1.4pt] (r0)--(r1);
 \end{scope}
 \draw[nextcall] (7.95,.22) rectangle (8.75,1.37);
 \draw[zoom] (8.35,.2) to[out=-60,in=-120] (12.36,-.03);
 \begin{scope}[shift={(11.70,0)}]
  \draw[ink,line width=.7pt,rounded corners=6pt] (0,0) rectangle (3.6,2.55);
  \node[bound] at (1.80,2.94) {$D=3$, $L=2$};
  \foreach \xx in {.68,1.80}{
   \node[piv] (v) at (\xx,2.05) {};
   \draw[child] (\xx-.42,.22) rectangle (\xx+.42,1.37);
   \node[dot] (u) at (\xx,.80) {};
   \draw[fan,shorten <=.6pt,shorten >=1.4pt] (v)--(u);
  }
  \draw[residue] (2.50,.22) rectangle (3.34,1.37);
  \node[dot] at (2.92,.80) {};
  \draw[nextcall] (.26,.22) rectangle (1.10,1.37);
  \draw[zoom] (.68,.2) to[out=-60,in=-120] (5.70,-.03);
 \end{scope}
 \begin{scope}[shift={(15.60,0)}]
  \draw[ink,line width=.7pt,rounded corners=6pt] (0,0) rectangle (3.6,2.55);
  \node[bound] at (1.80,2.94) {$D=2$, $L=1$};
  \node[piv] at (1.8,2.05) {};
  \draw[child] (1.38,.22) rectangle (2.22,1.37);
  \node[font=\small] at (1.8,.80) {$\emptyset$};
 \end{scope}
 \node[note,anchor=west] at (0,-1.34) {pivots in entry-count order $\longrightarrow$};
 \draw[old,line width=.7pt] (6.27,-1.34)--(7.02,-1.34);
 \node[note,anchor=west] at (7.05,-1.34) {arc to an earlier group};
 \node[note,anchor=east] at (19.20,-1.34) {no further call};
\end{tikzpicture}
\caption{\textbf{Five depths from $D=h=2^{100}$.}
The shaded boxes hold the proper descendants of the pivots above them,
and the dashed boxes hold the remainders. Numbers count terminals, so
opening the outlined box at each step gives successive calls on $99$,
$21$, $5$ and finally just one terminal.}\label{fig:nest}
\end{figure}
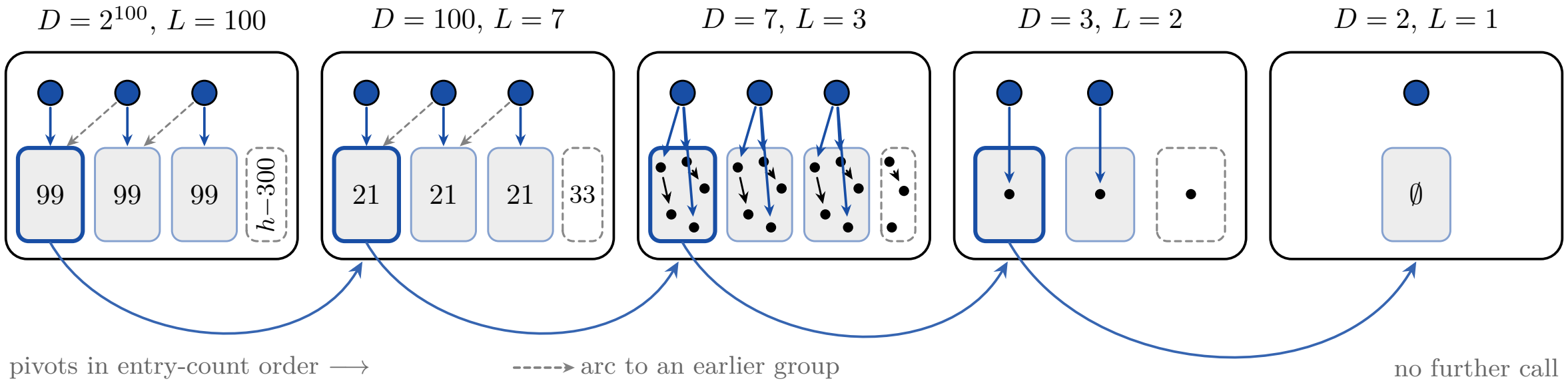

Combining these per-level and global bounds yields the compression
theorem.

\begin{compressionagain}[Compression]\compressionTheorem\end{compressionagain}
\begin{proof}
The initial call $\Proc(W,h)$ satisfies~\eqref{eq:entry} with $A=W$ and
$D=h$. Along the branch given by Lemma~\ref{lem:schedule}, the bound
drops from $D$ to $\lceil\log D\rceil$ at each recursive step, so there
are at most $\ls h$ depths with $D>1$ (\fig{fig:nest}). Summing the
preceding bounds therefore gives at most
$b=(6h+4k)\ls h+2h+3k$ binary choices on this branch.

To turn this into an algorithm, we fix an input order for
vertices and arcs and use it for every tie-breaking rule and subset
specification, exploring the search tree depth first while stopping any
branch that exceeds $b$ binary choices. We also reject out-of-range
guesses and any separator budget exceeding $h+k$. On the intended
branch, each call to $\CutOff$ uses a separator of size at most $k$ and
each temporary separator for a group has size at most $h+k$
by~\eqref{eq:charge}, so these restrictions preserve a successful branch
whenever a solution exists. Conversely, Lemma~\ref{lem:sound} guarantees
a valid permitted feedback arc set on every branch that processes all
terminals within budget.

To bound the work along an arbitrary branch, observe that every
completed call processes precisely its input set $A$, which follows
inductively from the checks in Algorithm~1 and the fact that $\CutOff$
discards one current terminal at a time. Whenever a child call fails, no
later sibling is started on that branch, while every earlier sibling has
completed and removed its assigned terminals, so sibling calls have
disjoint input sets even on a branch that eventually fails. There are
therefore at most $h(1+\ls h)$ nonempty calls along any branch. Within
each call, operations on terminal sets and counts take time polynomial in
$h+k$, and by Lemma~\ref{lem:branch} and standard graph searches each
separator search and graph update takes $(h+k+1)^{O(1)}N$ time, which
bounds the total time along a branch up to a polynomial factor in $h+k$.

Since the search tree has at most $2^b$ leaves, this establishes the
stated running time. Finally, after capping $k$ at the number of
permitted arcs, a depth-first traversal stores only polynomially many
graphs, sets, and branch choices at a time, giving polynomial space.
\end{proof}

\begin{remark}
The $\ls h$ factor in Theorem~\ref{thm:compression} arises directly from
the recursion depth in~\eqref{eq:charge}. Each level pays $O(h+k)$
binary choices to guess and order the pivots, which drops the
reachability bound from $D$ to $\lceil\log D\rceil$, so eliminating this
factor within our framework appears to require either avoiding a linear
per-level overhead in $h+k$ or shrinking the reachability bound even
faster.
\end{remark}

\subsection{From compression to linear-time algorithms}\label{sec:linear}

We have used recursion inside compression to avoid enumerating all
permutations in a single compression step. Inserting the vertices of the
entire graph one at a time, however, would still incur $n$ such steps, so
we now apply the outer recursion of the linear-time algorithm described
in \sref{sec:overview} to eliminate this factor.

\begin{mainagain}\mainTheorem\end{mainagain}
\begin{proof}
We invoke the recursive compression theorem of Lokshtanov, Ramanujan,
and Saurabh~\cite[Theorem~3.7 and Section~3.1.1]{LRS}, specialized to DFVS
(see also~\cite[Lemma~2]{XX}). That theorem requires a subroutine that,
given an \emph{arbitrary} feedback vertex set $Z$, returns a
\emph{minimum} solution of size at most $k$ or correctly reports
failure. If this subroutine runs in $O(f(k)|Z|(n+m))$ time for nonempty
$Z$, where $f(k)\ge k$ and $f(k-1)\le f(k)/2$, then the resulting
algorithm runs in $O(k f(k)(n+m))$ time.

To implement the required subroutine, we return the empty set if $Z$ is
empty, and otherwise start from the acyclic graph obtained by deleting
$Z$ and reinsert the vertices of $Z$ one by one. At each insertion, we
form $W_0$ from the preceding optimal solution together with the newly
inserted vertex and run compression on trial budgets $j=0,\ldots,k$ in
increasing order with this same $W_0$, stopping at the first success to
obtain a minimum solution for the current graph (or concluding that the
graph already requires more than $k$ deletions if all trials fail). The
split graph has size $O(n+m)$ and $h\le k+1$ terminals, even though $h$
may exceed $j+1$ for a smaller trial budget $j$. By
Theorem~\ref{thm:compression}, the time per insertion is bounded by
$f(k)(n+m)$ for $f(k)=2^{c(k+1)(1+\ls(k+1))}$ with a sufficiently large
integer $c$, a function that satisfies both growth conditions.

To verify the remaining structural hypotheses of the recursive
compression theorem, note first that looped vertices may be deleted in
advance as forced choices (reducing $k$ accordingly), and duplicate
parallel arcs can be removed in linear time by marking heads separately
for each tail. Moreover, the class of DAGs is hereditary, recognizable in linear
time, and determined by its strongly connected components. For the
auxiliary vertex pair required by the theorem, we locate any cycle arc
$uv$ and return $(v,u)$, since any feedback vertex set avoiding $u$ and
$v$ must separate $v$ from $u$ to prevent the arc $uv$ from completing a
cycle.

The recursion in the proof of~\cite[Section~3.2]{LRS} can be executed
depth first. Because each recursive call either decreases the budget or
shrinks the instance at the same budget, each stack frame holds only
graphs and partial solutions of polynomial size, and all local work
outside compression and recursive calls takes polynomial time,
polynomial space suffices.

Finally, to obtain a minimum solution for the original digraph, we first
test acyclicity and return the empty set if the test succeeds, and
otherwise run the algorithm on the original digraph for
$i=1,\ldots,\min\{k,n\}$, stopping at the first success. By the growth
condition on $f$, we have $\sum_{i=1}^k i f(i)\le 2k f(k)$, so these
calls together take $O(k f(k)(n+m))$ time, and the inequality
$\ls(k+1)\le 1+\ls k$ gives the stated bound.
\end{proof}

A standard expansion reducing permitted arcs to deletable vertices
gives the same time and space bounds for \dfas{}.

\begin{corollary}\label{cor:dfas}
Given an $n$-vertex, $m$-arc digraph, a set of permitted arcs and
an integer $k\ge 1$, a minimum permitted feedback arc set of size at
most $k$ can be found, or its nonexistence reported, in
$2^{O(k(1+\ls k))}(n+m)$ time and polynomial space.
\end{corollary}
\begin{proof}
We first cap $k$ at the number of permitted arcs and test acyclicity
directly if the resulting budget is zero. To build an equivalent
vertex-deletion instance, we replace every original vertex with $k+1$
independent copies and subdivide each original arc $uv$ by introducing a
distinct subdivision vertex $s_{uv}$ (for a permitted arc) or $k+1$
distinct subdivision vertices (for a permanent arc), joining all copies
of $u$ to each subdivision vertex and each subdivision vertex to all
copies of $v$. Any vertex deletion set of size at most $k$ must leave at
least one copy of every original vertex and at least one subdivision
vertex for every permanent arc. Consequently, any cycle surviving after
deleting only the permitted arcs whose subdivision vertices were removed
lifts to a surviving cycle in the expanded graph, while conversely every
cycle in the expanded graph projects to a closed directed walk
containing a cycle in the original graph. The optimums therefore coincide
whenever either is at most $k$. Since this variant of the standard
reduction~\cite{LRS} has size $O((k+1)^2(n+m))$, applying
Theorem~\ref{thm:main} and projecting the resulting vertex set back to
the permitted arcs completes the proof.
\end{proof}

\section*{Use of AI tools}
ChatGPT (OpenAI) assisted with developing the algorithm starting from personal notes of the authors on the problem in general plus extensions to \cite{LRS,LMRSZ} (the $2-\epsilon$-approximation in $c^{k}$ time, in particular). It also helped fill in details in the manuscript, checking the arguments and
references, and preparing TikZ fragments for the figures.

\end{document}